\pdfoutput=1
\RequirePackage{fix-cm}
\documentclass[reqno]{amsproc}
\usepackage[T1]{fontenc}
\usepackage{lmodern}
\usepackage{microtype}

\usepackage{amssymb}
\usepackage{mathtools}
\usepackage[unicode,psdextra]{hyperref}

\usepackage{graphicx}

\usepackage[citation-order,nobysame]{amsrefs}
\usepackage{xyzbib}

\numberwithin{equation}{section}
\mathtoolsset{showonlyrefs}

\numberwithin{equation}{section}
\let\cite=\cites

\newcommand{\rme}{\mathrm{e}}
\newcommand{\rmi}{\mathrm{i}}
\newcommand{\rmd}{\mathrm{d}}
\newcommand{\rmh}{\mathrm{h}}
\newcommand{\rmv}{\mathrm{v}}

\newtheorem{theorem}{Theorem}[section]
\newtheorem{proposition}{Proposition}[section]

\newtheorem*{remark}{Remark}

\DeclareMathOperator{\Asym}{\mathcal{A}}

\newcommand{\Fhyper}[3]{ \,{}_{2}F_{1} \left(
  \left. \genfrac{}{}{0pt}{}{ #1 }{ #2 } \right| #3 \right) }

\begin{document}


\title{Boundary correlation functions of the five-vertex model}

\author{Filippo Colomo}
\address{INFN, Sezione di Firenze,\newline\indent
Via G. Sansone 1, 50019 Sesto Fiorentino (FI), Italy}
\email{colomo@fi.infn.it}

\author{Michelangelo Mannatzu}
\address{Dipartimento di Fisica, Universit\`a di Firenze,\newline\indent
Via G. Sansone 1, 50019 Sesto Fiorentino (FI), Italy}
\email{michelangelo.mannatzu@gmail.com}

\author{Andrea Maroncelli}
\address{Dipartimento di Fisica, Universit\`a di Firenze,\newline\indent
Via G. Sansone 1, 50019 Sesto Fiorentino (FI), Italy}
\email{andrea.maroncelli@unifi.it}

\author{Soufiane Oukassi}
\address{INFN, Sezione di Firenze,\newline\indent
Via G. Sansone 1, 50019 Sesto Fiorentino (FI), Italy}
\email{soufiane.oukassi@fi.infn.it}

\author{Andrei G. Pronko}
\address{Steklov Mathematical Institute,\newline\indent
Fontanka 27, 191023 St.~Petersburg, Russia}
\email{a.g.pronko@gmail.com}

\begin{abstract}
  We consider the five-vertex model on a rectangular domain of the
  square lattice, with the so-called `scalar-product' boundary
  conditions. We define the one-point boundary correlation functions
  of the model and address the problem of their evaluation. In
  particular we provide for them some representations in terms of
  multiple contour integrals, and as the correlation functions of some
  discrete log-gas. Representations of this kind are known to be
  useful for the evaluation of the asymptotic behaviour in the scaling
  limit.
\end{abstract}

\maketitle
\section{Introduction}\label{sec:intro}

The five-vertex model was originally proposed as a model of crystal
growth or evaporation, in relation with the terrace-ledge-kink
representation of a crystal surface \cite{G-90}.
It can be seen as a particular instance of the six-vertex
model, with one of its Boltzmann weights set to zero
\cite{GLT-90}. Exact solution 
and phase diagram under periodic boundary conditions were worked out
in \cite{GBL-93}. The model was further studied in connection with
interacting domain walls \cite{NK-94}, and as an interacting
generalization of the honeycomb dimer model \cite{HWKK-96}.  More
recently, interest in the five-vertex model has also been driven by
its relation to symmetric functions and various topics in combinatorics
\cite{MS-13,MS-14,M-20,BBBG-21,BS-22,GZj-23,dGKWZ-26}.

Our study of the five-vertex model is motivated by the fact that,
under specific choices of fixed boundary conditions, it exhibits phase
separation and limit shape phenomena, much like its forefather, the
six-vertex model. In recent times, significant progress has been
made toward understanding the scaling properties of the five-vertex
model in a rather general setup, via variational methods
\cite{dGKW-21,KP-22a,KP-22b,KP-24}. 

Here we consider the five-vertex model with `scalar-product'
(or `boxed plane partition')  boundary 
conditions for which determinant formulas for the partition function 
have been known for some time \cite{B-08,B-10,BM-15,BM-24}. 
For homogeneous weights one such representation appears to be a Hankel  
determinant which can be identified as the $\tau$-function of 
Painlev\'e~VI \cite{P-16,BP-21}. This observation made it later 
possible to construct the asymptotic behavior of the partition
function for large lattice sizes \cite{BP-24}. 

An alternative approach consists in rewriting the 
same Hankel determinant representation as the partition
function of a discrete log-gas, and evaluating its behaviour in the
scaling limit using standard random matrix techniques \cite{CMP-25}.
It has some advantage when addressing the evaluation of 
the boundary correlation functions of the model, 
with the ultimate goal of the determination of the
arctic curves of the model, via the `tangent method' \cite{CS-16}. 
In view of this, our strategy is the following. First, to represent 
the boundary correlation functions of the model as `modified' 
Hankel determinants, i.e., Hankel determinants with one modified 
row or column, in the spirit of \cite{BPZ-02,S-06}, next, 
to rewrite them as one-point functions of
some log-gas, along the lines of \cite{Zj-98}, and finally to
evaluate their scaling limit behavior by using standard tools from
random matrix models \cite{BKMM-07,F-10}. Such a strategy has already
proved fruitful in various cases \cite{CPZj-10,CPS-19,BCMP-23}.

In the present paper we focus on the first two steps of the strategy
depicted above. Specifically, building on some preliminary results in
\cite{M-24}, we work out suitable representations for the one-point
boundary correlation functions, or, more precisely, for the partition
function with one inhomogeneous spectral parameter, in terms of some
modified Hankel determinant. Next we rewrite them as (possibly
one-point) correlation functions of some discrete log-gas. The
subsequent evaluation of their asymptotic behaviour in the scaling
limit, and of the arctic curves via the `tangent method', requires
completely different technical tools and will be provided elsewhere.

The paper is organized as follows. In the next Section we review the
model and recall some relevant results.  In Section~3, we define the
horizontal and vertical boundary one-point correlation functions, and
relate them to the partition function with one horizontal,
respectively vertical, inhomogeneity (i.e., free spectral
parameter). In Sections~4 and ~5, we represent these two quantities as
modified Hankel determinants, and as multiple contour integrals.
Finally, in Section~6 we rewrite them as correlation functions of some
discrete log-gas, with Theorems \ref{prop:hv_log} and
\ref{prop:hh_log} representing the main outcome of the paper.  Some side
results and technical details are given in four Appendices.

\section{The five-vertex model with scalar-product boundary
  conditions}\label{sec:model}

We consider the five-vertex model on a square lattice, resulting from
the intersection of $L$ vertical and $M$ horizontal lines (the
$L\times M$ lattice), with a specific choice of fixed boundary
conditions, namely `boxed-plane-partition', or `scalar-product'
boundary conditions \cite{KBI-93,B-10}.

\begin{figure}[t]
\includegraphics{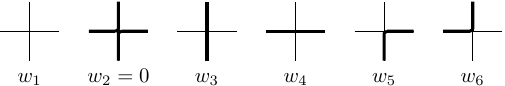}
\caption{The six vertex configurations of the six-vertex model,
  represented in terms of lines, and their Boltzmann weights in the
  five-vertex model.}\label{fig-vertices}
\end{figure}

The five-vertex model is a particular instance of the six-vertex
model, with one of its Boltzmann weights set equal to zero. The
configurations of the model can be represented in terms of arrows, or
equivalently, in terms of thick and thin (or full and empty) edges,
with the thick edges describing lattice paths flowing through the
lattice \cite{B-82}. 
We will use this last representation, with the conventions of
Fig.~\ref{fig-vertices}.

We choose the following parameterization for the Boltzmann weights of
the model:
\begin{equation}\label{eq:weights}
  w_1=\frac{\alpha}{\Delta}\frac{x-1}{\sqrt{x}},\qquad
  w_3=\frac{\sqrt{x}}{\alpha},\qquad w_4=\alpha \sqrt{x}, \qquad
  w_5=w_6=1,
\end{equation}
see Fig.~\ref{fig-vertices}.  The parameter $\alpha\geq 0$ may be
interpreted in terms of an external electric field,
$\alpha\simeq\exp(E_y)$. In QISM context, $x>0$ may be viewed as (the
square of) a spectral parameter, and $\Delta\in\mathbb{R}$ as a
crossing parameter. We have $x\in(0,1)$ for $\Delta<0$, and
$x\in(1,\infty)$ for $\Delta>0$. The parameter $\Delta$ may be defined
independently of the parameterization as follows: $\Delta:=(w_3w_4 -
w_5w_6)/(w_1w_3)$.
The free-fermion point of the model is obtained by setting
$x=\rme^{\Delta v}$, and sending $\Delta \to 0$.

\begin{figure}[t]
\includegraphics{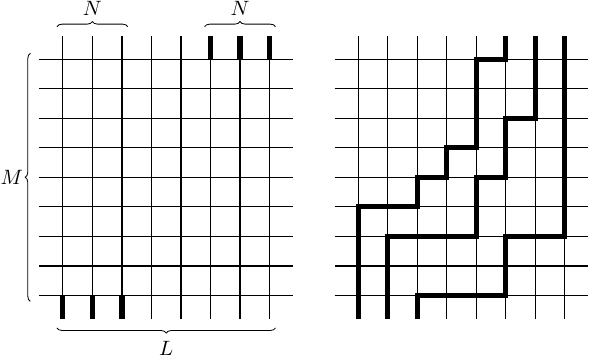}
\caption{The $L\times M$ lattice, with scalar-product boundary
  conditions (left), and a possible configuration of the model
  (right). Here $L=8$, $M=9$, and $N=3$.}\label{fig-ScalarProductBC}
\end{figure}

The scalar-product boundary conditions correspond to fixing $N$ paths
entering vertically from the $N$ rightmost top boundary edges, and
exiting vertically from the $N$ leftmost bottom boundary edges, see
Fig.~\ref{fig-ScalarProductBC}. 

Considering the inhomogeneous version of the model, we introduce
vertical spectral parameters $x_j$, $j=1,\dots,L$, labelled from left
to right, and horizontal ones $\xi_k$, $k=1,\dots,M$, labelled from
top to bottom. The Boltzmann weight of the $i$th vertex configuration
($i=1,3,4,5,6$) at the intersection of the $j$th vertical and $k$th
horizontal lines becomes $w_i(x_j/\xi_k)$. We denote the set of
horizontal and vertical spectral parameters by $\vec{\xi}$ and
$\vec{x}$, respectively.

The partition function is defined in
the usual way,
\begin{equation}
  Z(\vec{x};\vec{\xi}):=\sum_{\{\mathrm{C}\}}\prod_{j=1}^L
  \prod_{k=1}^M W_{jk}(\mathrm{C}),
\end{equation}
where $W_{jk}(\mathrm{C})$ is the Boltzmann weight of the vertex at
the intersection of the $j$th vertical and $k$th horizontal line;
$W_{jk}(\mathrm{C})=w_i(x_j/\xi_k)$, where the value $i=1,3,4,5,6$, is
determined by the configuration $\mathrm{C}$.

The partition function depends of course on the $L$ vertical spectral
parameters, $\vec{x}$, and the $M$ horizontal ones, $\vec{\xi}$. It
also depends on the geometric parameters, $L$, $M$, $N$, and on the
`physical' ones, $\alpha$, $\Delta$. When no confusion may
arise, the dependence from these parameters will not be indicated
explicitly.

A fundamental result in this context is the
representation for the partition function of the inhomogeneous model
proposed in \cite{BP-21}, Thm. 1.

\begin{theorem}[Burenev--Pronko \cite{BP-21}] The partition function of the
  inhomogeneous five-vertex model on the $L\times M$ lattice, with
  $N$-lines scalar-product boundary conditions, $L\geq 2N$, admits the
  following determinant representation:
\begin{equation}\label{eq:Zinhom}
  Z(\vec{x};\vec{\xi})=\frac{\alpha^{M(L-2N)}}{\Delta^{(M-N)(L-N)}}
  \prod_{j=1}^{L-2N} \sqrt{x_{N+j}}\prod_{1\leq j < k\leq L}
  \frac{1}{x_k-x_j}\det \mathcal{V},
\end{equation}
where $\mathcal{V}$ is an $L\times L$ matrix with entries
\begin{equation}\label{eq:Vij}
  \mathcal{V}_{ij}=\begin{cases}
  d(x_j;\vec{\xi})x_j^{i-1} & i=1,\dots,N,\\
  a(x_j;\vec{\xi})x_j^{i-N-1} & i=N+1,\dots,L.
  \end{cases}
\end{equation}
Here the functions $a(x;\vec{\xi})$ and
$d(x;\vec{\xi})$ are given by
\begin{equation}\label{eq:adofxxi}
  a(x;\vec{\xi})=x^{N-1/2}\prod_{l=1}^M
  \frac{x-\xi_l}{\sqrt{x\xi_l}},
  \qquad d(x;\vec{\xi})=\sqrt{x}\prod_{l=1}^M\sqrt{\frac{x}{\xi_l}}.
\end{equation}
  When $L<2N$, the partition function $Z(\vec{x};\vec{\xi})$ is
  obtained by replacing
  \begin{equation}
    \prod_{j=1}^{L-2N} \sqrt{x_{N+j}} \quad \to \quad \prod_{j=1}^{2N-L}
    \frac{1}{\sqrt{x_{L-N+j}}} 
  \end{equation}
  in \eqref{eq:Zinhom}.
\end{theorem}
Note that the inhomogeneous partition function is invariant under
permutations of its horizontal spectral parameters $\vec{\xi}$.
Concerning the vertical spectral parameters, the inhomogeneous
partition function is invariant under permutations of its variables
within each of the two sets $\{x_1,\dots,x_N\}\cup
\{x_{L-N+1},\dots,x_{L}\}$ and $\{x_{N+1},\dots,x_{L-N}\}$, when $L
>2N$, and under permutations of its variables within each of the two
sets $\{x_1,\dots,x_{L-N}\}\cup\{x_{N+1},\dots,x_{L}\}$, and
$\{x_{L-N+1},\dots,x_{N}\}$, when $L < 2N$, see \cite{BP-21}, in
particular Prop.~4 therein, for details. Such properties will be used
below.

Representation \eqref{eq:Zinhom} involves the determinant of an
$L\times L$ matrix.  The dependence of $Z$ on $M$ is only through the
functions $a(x;\vec{\xi})$ and $d(x;\vec{\xi})$. The homogeneous limit
of the partition function, that is $\xi_i\to 1$, $i=1,\dots, M$,
$x_j\to x$, $j=1,\dots, L$, may be evaluated by Taylor expansion and
column subtraction, along the lines of \cite{ICK-92}. The obtained
expression may be further manipulated to obtain various determinantal
representations in terms of matrices of sizes $L$, $L-N$, or $N$, some of
Hankel type, and possibly involving hypergeometric functions
\cite{BP-21,BP-24}.  Here we will frequently refer to the following.

\begin{proposition}[Burenev--Pronko \cite{BP-21}]
  The partition function of the homogeneous five-vertex model on the
  $L\times M$ lattice, with $N$-lines scalar-product boundary
  conditions admits the following Hankel determinant representation:
\begin{equation}\label{eq:ZhomN}
  Z=C_1
  \left[a(x)\right]^L\det K,
\end{equation}
where
\begin{equation}\label{eq:C1}
C_1:=(-1)^{NL+N(N+1)/2}\frac{\alpha^{M(L-2N)}}{\Delta^{(M-N)(L-N)}}x^{\frac{L}{2}-N},
\end{equation}
and the $N\times N$ matrix $K$ has entries
\begin{equation}\label{eq:K_entries}
  K_{ij}=
  \frac{1}{(L-i-j+1)!}\partial_x^{L-i-j+1}\frac{d(x)}{a(x)},
   \qquad i,j=1,\dots,N.  
  \end{equation}
The two functions
\begin{equation}\label{eq:adofx} 
  a(x)=(x-1)^Mx^{N-(M+1)/2},\qquad
  d(x)=x^{(M+1)/2},
\end{equation}
are obtained from \eqref{eq:adofxxi} by setting all the $\xi$'s equal
to 1.
\end{proposition}

Note that matrix \eqref{eq:ZhomN} in above representation differs from
the one provided in \cite{BP-21}, see Eq.~(3.11) therein, only by a
rearrangement of rows and columns in reverse order, $i\to N-i+1$ and
$j\to N-j+1$.

We shall build on these results, and their derivations, provided in
\cite{BP-21}, to work out some other representations for the
(generating functions for the) boundary correlation function, in terms
of contour integrals, and of discrete log-gases. Indeed such
representations are amenable for the evaluation of the asymptotic
behaviour of these correlation functions in the scaling limit.

\section{The boundary correlation functions}

Various types of boundary correlation functions may be considered for
the model, depending on the considered side of the domain.  To be more
precise, let us introduce the lattice coordinates
$(r,s)\in[1,L]\times[1,M]$, increasing rightward and downward,
respectively.

\subsection{The vertical boundary correlation
  function}\label{subsec:vert_bcf}
As a first example we consider the vertical boundary correlation
function, defined as follows. In the path description of the model,
let us focus on the leftmost path. For any given configuration,
starting from the top boundary, specifically from vertex $(L-N+1,1)$,
the leftmost path will typically run leftward and downward and reach
the first vertical line with a vertex of type 5, at some position
$(1,r)$. For example, in the configuration of
Fig.~\ref{fig-ScalarProductBC}, $r=6$. Note that any given
configuration has always one and only one vertex of type 5 in the
first vertical line, and that, due to the boundary conditions, this
may occur at most at position $(1,M-N+1)$.

We define the (left) vertical boundary correlation function $H_\rmv^{(r)}$
as the probability of observing a vertex of type 5 at position
$(1,r)$, with $r=1,\dots,M-N+1$. It follows from the symmetry of the
model that $H_\rmv^{(r)}$ also gives the probability of observing a vertex
of type 6 at position $(L,M-r+1)$. Clearly, $H_\rmv^{(r)}$ depends of
course on the geometric parameters $L$, $M$, and $N$, and on the
physical ones $\alpha$, $\Delta$, and $x$.

The vertical boundary correlation function is directly related to the
partition function with one vertical inhomogeneity. Indeed, letting
\begin{equation}\label{eq:Zofy}
  Z_\rmv(y):=\lim_{x_2,\dots,x_{L}\to x} \ \lim_{\xi_1,\dots,\xi_M\to 1}
  Z(y,x_2,\dots,x_{L};\xi_1,\dots,\xi_M),
\end{equation}
we have
\begin{align}\label{eq:Zvofy}
  \frac{Z_\rmv(y)}{Z}&= \left[\frac{w_3(y)}{w_3(x)}\right]^{M-1}
  \frac{w_5(y)}{w_5(x)}\sum_{r=1}^{M-N+1} H_\rmv^{(r)}
  \left[\frac{w_1(y)w_3(x)}{w_1(x)w_3(y)}\right]^{r-1}\\ &=
   \left(\frac{y}{x}\right)^{(M-1)/2}\sum_{r=1}^{M-N+1} 
  H_\rmv^{(r)}\left(\frac{x(y-1)}{y(x-1)}\right)^{r-1}.
\end{align}
This follows simply from writing the partition function as a sum over
subsets of configurations with a vertex of type 5 at position $(1,r)$.

Let us define the generating function for the vertical boundary
correlation function,
\begin{equation}\label{eq:h_vert}
  h_\rmv(z):=\sum_{r=1}^{M-N+1}H_\rmv^{(r)}z^{r-1},\qquad h_\rmv(1)=1.
\end{equation}
By comparison with \eqref{eq:Zvofy}, we have
\begin{equation}\label{eq:h_vert2}
  h_\rmv(z)=\left(\frac{x}{y}\right)^{(M-1)/2}
  \frac{Z_\rmv(y)}{Z},
\end{equation}
where the variables $y$ and $z$ are related by
\begin{equation}
y=\frac{x}{x+z(1-x)}, 
\end{equation}
or
\begin{equation}
z=\frac{x(y-1)}{y(x-1)}.
\end{equation}
It is clear from the definition that $h_\rmv(z)$ is a polynomial of degree
$M-N$ in $z$. This is not evident from relation\eqref{eq:h_vert2}, but
it will become apparent later on.

Summing up, we have thus shown that the partition function with one
vertical inhomogeneity is essentially the generating function for the
vertical boundary correlation function. This simple relation was first
observed in the context of the six-vertex model with domain wall
boundary conditions \cite{Ze-96,S-06}.

\subsection{The horizontal boundary correlation
  function}\label{subsec:horiz_bcf} In the same spirit, we may define
the (top) horizontal boundary correlation function. Again, let us
focus on the leftmost path. For any given configuration, starting from
vertex $(L-N+1,1)$, it will typically run leftward and leave the first
horizontal line downward at some lattice site $(r,1)$. For instance,
in the configuration of Fig.~\ref{fig-ScalarProductBC}, $r=5$. However
now this may occur with a vertex of type $5$, for $r=1,\dots, L-N$, or
of type $3$, when $r=L-N+1$.  For these reasons it is more suitable to
define the horizontal boundary correlation function in terms of edge,
rather than vertex, configuration.

We  define the (top) horizontal boundary correlation $H_\rmh^{(r)}$ as the
probability of observing a thick edge in the top row at position
$(r,1)$, $r=1,\dots,L-N+1$.  Due to the boundary conditions, $H_\rmh^{(r)}$
must vanish when $r=L-N+2,\dots,L$. It follows from the symmetries of
the model that $H_\rmh^{(r)}$ also gives the probability of having a thick
vertical edge in the bottom row at position $L-r+1$. Clearly,
$H_\rmh^{(r)}$ depends also on the other  parameters of the model.

Similarly to the vertical case discussed above, the horizontal
boundary correlation function is directly related to the partition
function with one horizontal inhomogeneity. Indeed, letting
\begin{equation}\label{eq:Zofxi}
  Z_\rmh(\xi):=\lim_{x_1,\dots,x_L\to x}\ \lim_{\xi_2,\dots,\xi_M\to 1}
  Z(x_1,\dots,x_L;\xi,\xi_2,\dots,\xi_M)
\end{equation}
we have
\begin{align}
  \frac{Z_\rmh(\xi)}{Z}&=
  \left[\frac{w_3(x/\xi)}{w_3(x)}\right]^{N-1}
  \left[\frac{w_4(x/\xi)}{w_4(x)}\right]^{L-N-1}
  \sum_{r=1}^{L-N}H_\rmh^{(r)}
  \left[\frac{w_1(x/\xi)w_4(x)}{w_1(x)w_4(x/\xi)}\right]^{r-1}
  \\
  &\qquad\qquad\qquad\qquad\qquad +H_\rmh^{(L-N+1)}
  \left[\frac{w_1(x/\xi)}{w_1(x)}\right]^{L-N}
  \left[\frac{w_3(x/\xi)}{w_3(x)}\right]^{N}
  \\
  &=\xi^{(2-L)/2}\sum_{r=1}^{L-N}H_\rmh^{(r)}
  \left[\frac{x-\xi}{x-1}\right]^{r-1}
  +H_\rmh^{(L-N+1)}
  \left(\frac{x-\xi}{x-1}\right)^{L-N}\xi^{-L/2}.
  \label{eq:Zhofxi}
\end{align}
This follows from  writing the partition function as a sum over subsets
of configurations with a vertical thick edge at the $r$th position in
the first row.

Let us define, in analogy with the vertical case, the
generating function $h_\rmh(z)$ for the horizontal boundary correlation
function,
\begin{equation}\label{eq:h_horiz}
  h_\rmh(z):=\sum_{r=1}^{L-N+1}H_\rmh^{(r)}z^{r-1}, \qquad h_\rmh(1)=1.
\end{equation}
By comparison with \eqref{eq:Zhofxi}, we have
\begin{equation}\label{eq:h_horiz_ofz}
  h_\rmh(z)=\xi^{(L-2)/2}\frac{Z_\rmh(\xi)}{Z}+\frac{\xi-1}{\xi}H_\rmh^{(L-N+1)}
  \left[\frac{x-\xi}{x-1}\right]^{L-N},
\end{equation}
where the variables $\xi$ and $z$ are related by
\begin{equation}
   \xi=x+z(1-x), 
\end{equation}
or
\begin{equation}
z=\frac{x-\xi}{x-1}.
\end{equation}
It is clear from the definition that $h_\rmh(z)$ is a polynomial of
degree $L-N$ in $z$. This is not evident from relation
\eqref{eq:h_horiz_ofz}, but it will become apparent later on.

The relation between the partially inhomogeneous partition function
and the generating function appears here to be more involved with
respect to the vertical boundary correlation function. In principle,
the additional term will be washed out in the scaling limit, in which
we are interested ultimately.  However, as long as we are dealing with
finite values of the geometric parameters of the model, we need to
take it into account.

Note that the additional term is easily evaluated in terms of the the
partition function of the model on a domain of the square lattice with
$M-1$ horizontal lines (instead of $M$):
\begin{equation}\label{eq:H_LmNp1}
  H_\rmh^{(L-N+1)}=\frac{1}{Z}[w_1(x)]^{L-N}[w_3(x)]^{N}Z_{L,M-1,N}.
\end{equation}
In the same spirit, it is easily seen that
\begin{equation}
  H_\rmh^{(1)}=H_\rmv^{(1)}=\frac{1}{Z}[w_3(x)]^{M+N-2}[w_4(x)]^{L-N-1}w_5w_6
  Z_{L-1,M-1,N-1},
\end{equation}
where $Z_{L-1,M-1,N-1}$ denotes the homogeneous partition function on
the $(L-1)\times(M-1)$ lattice with $N-1$ lines.

\subsection{The diagonal boundary correlation function}
The definition of the model, together with the choice of scalar
product boundary conditions, implies the presence of two triangular
regions, in the top-right and bottom-left corners of the domain, whose
vertices are all of type 3. In correspondence of these two regions,
the horizontal and vertical boundary correlations function cannot
provide any useful information.

To be more specific, let us consider the top-right corner of the
domain.  Let $(r,s)\in[1,L]\times[1,M]$ be the lattice coordinates,
increasing rightward and downward, respectively. It is clear that all
vertices of the considered domain with coordinates $(r,s)$ such that
$r-s>L-N$ are of type 3. Focussing now on the vertices on the line
$r-s=L-N$, there exist an integer $k\in[0,N]$, such that for $s\leq
k$ these are of type 6, while for $s> k$ they are of type 3. Note that
correspondingly, on the line of equation $r-s=L-N-1$ there is exactly
one vertex of type 1, at position $(L-N+k,k+1)$. For example, in the
configuration of Fig.~\ref{fig-ScalarProductBC}, $k=1$.

We define the diagonal boundary correlation function $H_\rmd^{(k)}$ as the
probability that the vertex of coordinates $(L-N+k,k+1)$ is of type 1.
The symmetry of the model implies that $H_\rmd^{(k)}$ also gives the
probability of observing a vertex of type 1 at position $(N-k+1,M-k)$.
Obviously, the diagonal correlation function $H_\rmd^{(k)}$ depends also on
the geometric and physical parameters of the model.

Unfortunately, we are unable to relate the diagonal boundary
correlation function $H_\rmd^{(k)}$ to any partially homogeneous
version of the partition function. Therefore the question of finding
some useful representation for $H_\rmd^{(k)}$, suitable for asymptotic
analysis, becomes very challenging.  In principle, some representation
could be worked out in the framework of the Quantum Inverse
Scattering method, possibly using also recent results for the
partition function of the five-vertex model on the $L\times M$
lattice, again with $N$ paths, but with generic positions of their
end-points on the top and/or bottom boundaries \cite{dGKWZ-26}. We
plan to address this question elsewhere.

\section{Determinant representations}\label{sec:Zihomdet}

We want here to evaluate the partition function in the partial
homogeneous limit, with one inhomogeneity, horizontal or vertical, in
terms of the determinant of some $N\times N$ matrix. As explained in
the previous Section, these partition functions are the basic blocks
to build analogous representations for the boundary correlation
functions.

\subsection{Partial homogeneous limit: one vertical
  inhomogeneity}\label{sec:Zofy} We consider the partition function in
the limit where all horizontal spectral parameters $\xi_j$'s,
$j=1,\dots,M$, are sent to 1, while all but one vertical spectral
parameters $x_j$'s, $j=1,\dots,L-1$, are sent to some fixed value
$x$. We rename for convenience the last, unfixed, spectral parameter
$x_L=y$. We define
\begin{equation}\label{eq:Zofydef}
  Z_\rmv(y):=\lim_{x_1,\dots,x_{L-1}\to x} \lim_{\xi_1,\dots,\xi_M\to 1}
  \left. Z(\vec{x};\vec{\xi})
  \right\vert_{x_L=y}.
\end{equation}
Note that, due to the invariance properties of the inhomogeneous
partition function under permutations of its spectral parameters, see
Section~\ref{sec:model}, the quantity $Z_\rmv(y)$ indeed
coincides with the one defined in \eqref{eq:Zofy}. The following holds.
\begin{proposition}\label{prop:Zofy_det}
  The partition function $Z_\rmv(y)$ may be represented as follows:
  \begin{equation}\label{eq:ZofyN}
    Z_\rmv(y)=C_1 [a(x)]^{L-1}a(y)\det K_\rmv(y),
  \end{equation}
where the $N\times N$ matrix $K_\rmv(y)$ has entries
\begin{equation}\label{eq:Kventries}
  [K_\rmv(y)]_{ij}=
    \begin{cases}\displaystyle
      \sum_{k=0}^{\infty}\frac{(y-x)^k}{(L+k-i)!}
  \partial_x^{L+k-i}\frac{d(x)}{a(x)}, &\qquad j=1,
    \\
    \displaystyle
    \frac{1}{(L-i-j+1)!}\partial_x^{L-i-j+1}\frac{d(x)}{a(x)}
    &\qquad j=2,\dots,N.
      \end{cases}
\end{equation}
The constant $C_1$ and the functions $a(x)$ and $d(x)$ have been
defined in \eqref{eq:C1} and \eqref{eq:adofx}, respectively.
\end{proposition}

\begin{proof}
Starting from \eqref{eq:Zinhom}, and following standard procedure,
that is Taylor expansion and column subtraction, along the lines of
\cite{ICK-92}, we get, in analogy with \cite{BP-21}, the following
expression:
\begin{equation}
 Z_\rmv(y)= \frac{\alpha^{M(L-2N)}}{\Delta^{(M-N)(L-N)}}
    \frac{x^{\frac{L}{2}-N}}{(y-x)^{L-1}} \det\mathcal{Q}_{L,N}(y)
\end{equation}
where the $L\times L$ matrix $\mathcal{Q}_{L,N}(y)$ reads
\begin{equation}
  (\mathcal{Q}_{L,N}(y))_{ij}=\left(\begin{array}{l|l}
  \frac{1}{(j-1)!}\partial_x^{j-1}\left[d(x)x^{i-1}\right] &
  d(y)y^{i-1} \\ &
  \\ \frac{1}{(j-1)!}\partial_x^{j-1}\left[a(x)x^{i-N-1}\right] &
  a(y)y^{i-N-1}
    \end{array}\right),
\end{equation}
where the vertical bar separates the first $L-1$ columns,
$j=1,\dots,L-1$, from the last one, $j=L$, and the two lines of the
matrix refer to the first $N$ rows, $i=1,\dots, N$, and to the last
$L-N$ rows, $i=N+1,\dots,L $, respectively.

We now go through the procedure explained in \cite{BP-21}, Sect.~3.1,
to obtain a determinant representation of size $N$ (or $L-N$).  First,
by repeated subtraction of rows, it can be shown that
\begin{equation}
  \det \mathcal{Q}_{L,N}(y)=\det\tilde{\mathcal{Q}}_{L,N}(y),
\end{equation}
where
\begin{equation}\label{eq:qtilde}
  (\tilde{\mathcal{Q}}_{L,N}(y))_{ij}=\left(\begin{array}{l|l}
  \frac{1}{(j-i)!}\partial_x^{j-i}d(x)&
  (y-x)^{i-1}d(y) \\ &
  \\ \frac{1}{(j+N-i)!}\partial_x^{j+N-i}a(x) &
  (y-x)^{i-N-1}a(y)
    \end{array}\right).
\end{equation}
Here and below, we set
\begin{equation}
  \frac{1}{n!}\partial_x^nf(x)=0,\qquad n =-1,-2,\dots.
  \end{equation}
The matrix \eqref{eq:qtilde} can be viewed as having a block form
\begin{equation}
  \tilde{\mathcal{Q}}_{L,N}(y)=\begin{pmatrix}
    \mathcal{A} & \mathcal{B} \\  \mathcal{C} & \mathcal{D}
    \end{pmatrix},
\end{equation}
where only matrices $\mathcal{B}$ and $\mathcal{D}$ depend on $y$, in
their last column. Note that one can always choose either $\mathcal{A}$
or $\mathcal{C}$ to be an upper triangular square matrix (of size
$N\times N$ or $(L-N)\times(L-N)$, respectively). Let us make here the
second choice. This means having
\begin{align}
  (\mathcal{A})_{ij}&=\frac{1}{(j-i)!}\partial_x^{j-i}d(x),
  &&\begin{cases}i=1,\dots,N\\j=1,\dots,L-N\end{cases}\\
      (\mathcal{B})_{ij}&=\frac{1}{(L-N+j-i)!}\partial_x^{L-N+j-i}d(x),
  &&\begin{cases}i=1,\dots,N\\j=1,\dots,N-1\end{cases}\\
     (\mathcal{B})_{iN}&=(y-x)^{i-1}d(y),
  &&\quad i=1,\dots,N\\
      (\mathcal{C})_{ij}&=\frac{1}{(j-i)!}\partial_x^{j-i}a(x),
  &&\begin{cases}i=1,\dots,L-N\\j=1,\dots,L-N\end{cases}\\
      (\mathcal{D})_{ij}&=\frac{1}{(L-N+j-i)!}\partial_x^{L-N+j-i}a(x),
  &&\begin{cases}i=1,\dots,L-N\\j=1,\dots,N-1\end{cases}\\
      (\mathcal{D})_{iN}&=(y-x)^{i-1}a(y),
  &&\quad i=1,\dots,L-N.
\end{align}
We may now  write
\begin{equation}
  \det\tilde{\mathcal{Q}}_{L,N}(y)=(-1)^{N(L-N)}\det\mathcal{C}
  \cdot\det(\mathcal{B}-\mathcal{A}\mathcal{C}^{-1}\mathcal{D}).
\end{equation}
Clearly, $\det\mathcal{C}=[a(x)]^{L-N}$. Also, the matrix
$\mathcal{C}$, being upper triangular, and furthermore, of Toeplitz
form, may be easily inverted:
\begin{equation}
  (\mathcal{C}^{-1})_{jk}=\frac{1}{(k-j)!}\partial_x^{k-j}\frac{1}{a(x)},
  \qquad j,k=1,\dots,L-N.
\end{equation}
We thus have
\begin{align}
  (\mathcal{A}\mathcal{C}^{-1})_{ik}
  &=\sum_{j=1}^{L-N}\frac{1}{(j-i)!}\partial_x^{j-i}d(x)
  \frac{1}{(k-j)!}\partial_x^{k-j}\frac{1}{a(x)}
  \\
  &=\frac{1}{(k-i)!}\partial_x^{k-i}\frac{d(x)}{a(x)},
  \end{align}
where $i=1,\dots,N$ and $k=1,\dots,L-N$.
Similarly,
\begin{align}
  (\mathcal{A}\mathcal{C}^{-1}\mathcal{D})_{il}
  &=\sum_{k=1}^{L-N}\frac{1}{(k-i)!}\partial_x^{k-i}\frac{d(x)}{a(x)}
  \frac{1}{(L-N+l-k)!}\partial_x^{L-N+l-k}a(x)
  \\
  &=\frac{1}{(L-N+l-i)!}\sum_{k=0}^{L-N-i}\binom{L-N+l-i}{k}
  \ \partial_x^{k}\frac{d(x)}{a(x)}\ \partial_x^{L-N+l-k-i}a(x),
  \label{eq:ACDil}
  \end{align}
where $i=1,\dots,N$ and $l=1,\dots,N-1$, and
\begin{align}
  (\mathcal{A}\mathcal{C}^{-1}\mathcal{D})_{iN}
  &=\sum_{k=1}^{L-N}\frac{1}{(k-i)!}\partial_x^{k-i}\frac{d(x)}{a(x)}
  (y-x)^{k-1}a(y)
  \\
  &=\sum_{k=0}^{L-N-i}\frac{(y-x)^k}{k!}
  \partial_x^{k}\frac{d(x)}{a(x)}(y-x)^{i-1}a(y),
  \end{align}
with $i=1,\dots,N$. 

Let us now rewrite as a sum the entries of $\mathcal{B}$ as well.
We have
\begin{align}
  \mathcal{B}_{il}&=\frac{1}{(L-N+l-i)!}\partial_x^{L-N+l-i}d(x)
  \\
  &=\frac{1}{(L-N+l-i)!}\sum_{k=0}^{L-N+l-i}\binom{L-N+l-i}{k}
  \partial_x^{k}\frac{d(x)}{a(x)}\partial_x^{L-N+l-i-k}a(x),
\end{align}
with $i=1,\dots,N$ and $l=1,\dots,N-1$. Note that the first $L-N-i+1$
terms of this sum exactly reproduce
$(\mathcal{A}\mathcal{C}^{-1}\mathcal{D})_{il}$, see
\eqref{eq:ACDil}, yielding
\begin{align}
  (\mathcal{B}-\mathcal{A}\mathcal{C}^{-1}\mathcal{D})_{il}&=
  \frac{1}{(L-N+l-i)!}\\
  &\qquad\qquad\times \sum_{k=L-N-i+1}^{L-N+l-i}\binom{L-N+l-i}{k}
  \partial_x^{k}\frac{d(x)}{a(x)}\partial_x^{L-N+l-i-k}a(x)
  \\
  &=\sum_{k=0}^{l-1}\frac{1}{k!(L-N+l-i-k)!}
  \partial_x^{L-N+l-i-k}\frac{d(x)}{a(x)}\partial_x^{k}a(x),
\end{align}
for $i=1,\dots,N$, and $l=1,\dots,N-1$.
As for the last column, we have
\begin{align}
  (\mathcal{B}-\mathcal{A}\mathcal{C}^{-1}\mathcal{D})_{iN}&=
  (y-x)^{i-1}d(y)-\sum_{k=0}^{L-N-i}\frac{(y-x)^k}{k!}
  \partial_x^{k}\frac{d(x)}{a(x)}(y-x)^{i-1}a(y),
  \\
  &=(y-x)^{i-1}a(y)\left[\frac{d(y)}{a(y)}
    -\sum_{k=0}^{L-N-i}\frac{(y-x)^k}{k!}
  \partial_x^{k}\frac{d(x)}{a(x)}      \right],
\end{align}
for $i=1,\dots,N$.

In evaluating the determinant of the matrix
$\mathcal{B}-\mathcal{A}\mathcal{C}^{-1}\mathcal{D}$, we observe the
following: its $l$th column, $l=1,\dots,N-1$, is expressed as a sum of
$l$ terms; except for the first term, $k=0$, the remaining part of
the sum is just a linear combination of previous columns, and may thus
be dropped, without affecting the evaluation of the determinant. In
other words, inside the determinant, we may replace
\begin{equation}\label{eq:firstrows}
  (\mathcal{B}-\mathcal{A}\mathcal{C}^{-1}\mathcal{D})_{il}
    \ \to\ \frac{a(x)}{(L-N+l-i)!}\partial_x^{L-N+l-i}\frac{d(x)}{a(x)}.
\end{equation}
for $i=1,\dots,N$, and $l=1,\dots,N-1$.

As for the $N$th column, as long as $x\not=1$ and $|y-x|<|x-1|$, the
function $\frac{d(y)}{a(y)}$ may be expanded in Taylor series around
$x$, yielding
\begin{align}
  (\mathcal{B}-\mathcal{A}\mathcal{C}^{-1}\mathcal{D})_{iN}&=a(y)
  \sum_{k=L-N-i+1}^\infty\frac{(y-x)^{k+i-1}}{k!}\partial_x^k\frac{d(x)}{a(x)}
  \\
  &= a(y) \sum_{k=0}^\infty\frac{(y-x)^{L-N+k}}{(k+L-N-i+1)!}
  \partial_x^{k+L-N-i+1}\frac{d(x)}{a(x)}\label{eq:BmACDiN}
\end{align}
which, inside the determinant, using again column  subtraction, see
\eqref{eq:firstrows}, may be replaced with
\begin{equation}
  (\mathcal{B}-\mathcal{A}\mathcal{C}^{-1}\mathcal{D})_{iN}
   \ \to\  a(y) \sum_{k=N-1}^\infty\frac{(y-x)^{L-N+k}}{(k+L-N-i+1)!}
  \partial_x^{k+L-N-i+1}\frac{d(x)}{a(x)}
\end{equation}
or equivalently,
\begin{equation}
  (\mathcal{B}-\mathcal{A}\mathcal{C}^{-1}\mathcal{D})_{iN}
   \ \to\  (y-x)^{L-1}a(y) \sum_{k=0}^\infty\frac{(y-x)^{k}}{(k+L-i)!}
  \partial_x^{k+L-i}\frac{d(x)}{a(x)},
\end{equation}
for $i=1,\dots,N$.

We may thus write
\begin{align}
  &\det(\mathcal{B}-\mathcal{A}\mathcal{C}^{-1}\mathcal{D})=
  \\
  &=\det_{1\leq i,j\leq N}\left(a(x)K_{i,N-j+1}
  \bigg\vert
  (y-x)^{L-1}a(y)\sum_{k=0}^{\infty}\frac{(y-x)^k}{(L+k-i)!}
  \partial_x^{L+k-i}\frac{d(x)}{a(x)}\right)
\end{align}
where matrix $K$ has been defined in \eqref{eq:K_entries}, and the
vertical bar separates the first $N-1$ columns, $j=1,\dots,N-1$, from
the last one, $j=N$.

Recalling that
\begin{equation}
  \det\mathcal{Q}_{L,N}(y)=\det\mathcal{\tilde{Q}}_{L,N}(y)
  =(-1)^{N(L-N)}[a(x)]^{L-N}
  \det(\mathcal{B}-\mathcal{A}\mathcal{C}^{-1}\mathcal{D}),
\end{equation}
and reversing the order of columns, $j\to N-j+1$, we finally recover
\eqref{eq:ZofyN}.
\end{proof}

In the limit $y\to x$, \eqref{eq:ZofyN} clearly reproduces
\eqref{eq:ZhomN}, as expected.  As explained above, and in
\cite{BP-21}, one could resort to a different block decomposition of
the matrix $\mathcal{\tilde{Q}}_{L,N}(y)$, by selecting the top-left
block $\mathcal{A}$, instead of the bottom-left block $\mathcal{C}$ to
be a square upper triangular matrix. Applying the same procedure, one
obtains an alternative, `dual', representation for $Z_\rmv(y)$, in terms
of the determinant of an $(L-N)\times(L-N)$ matrix. We report it in
Appendix \ref{app:dual} for completeness.

\subsection{Partial homogeneous limit: one horizontal
  inhomogeneity}\label{sec:Zofxi}

We are interested in the limit where all vertical spectral parameters
$x_j$'s, $j=1,\dots,L$, are set equal to $x$, and all but one of the
horizontal spectral parameters $\xi_j$'s, $j=1,\dots,M$, are set equal
to $1$, while one of these, say $\xi_1$, is left as a variable;
renaming for convenience $\xi_1\to\xi$, we have
\begin{equation}
Z_\rmh(\xi):=\lim_{x_1,\dots,x_L\to x}\lim_{\xi_2,\dots,\xi_M\to
  1}\left. Z(\vec{x};\vec{\xi})\right\vert_{\xi_1=\xi}.
  \end{equation}
An $N\times N$ determinant representation is easily obtained by simply
replacing, in representation \eqref{eq:ZhomN}, the functions $a(x)$
and $d(x)$, defined in \eqref{eq:adofx} with the following ones:
\begin{equation}\label{eq:adofxi}
a(x;\xi)= \frac{1}{\sqrt{\xi}}\frac{x-\xi}{x-1} a(x),\qquad
d(x;\xi)=\frac{1}{\sqrt{\xi}}d(x).
\end{equation}
One may easily verify that all the procedure leading to representation
\eqref{eq:ZhomN} is unaffected by this replacement, and consequently,
the following holds.
\begin{proposition}\label{prop:Zofxi_det}
  The partition function $Z_\rmh(\xi)$ may be represented as follows:
\begin{equation}\label{eq:Zofxi_detN}
  Z_\rmh(\xi)=C_1
  \left[a(x;\xi)\right]^L\det K_\rmh(\xi),
\end{equation}
where the $N\times N$ matrix $K_\rmh(\xi)$ has entries
\begin{equation}
\label{eq:Zofxi_detN_entries}
  [K_\rmh(\xi)]_{ij}=
  \frac{1}{(L-i-j+1)!}\partial_x^{L-i-j+1}\frac{d(x,\xi)}{a(x,\xi)},
  \qquad i,j=1,\dots,N. 
\end{equation}
The constant $C_1$ is defined in \eqref{eq:C1} and the two functions
$a(x;\xi)$ and $d(x;\xi)$ are given by \eqref{eq:adofxi}.
\end{proposition}

In the limit $\xi\to 1$, \eqref{eq:Zofxi_detN} clearly reproduces
\eqref{eq:ZhomN}, as it should.  Just as for the previously considered
partially or totally homogeneous partition functions, a companion, or
dual, representation, involving the determinant of an
$(L-N)\times(L-N)$ matrix, may be derived as well. We report it in
Appendix~\ref{app:dual} for completeness.

\section{Contour integral representations}\label{sec:contour}

We shall now work out some integral representations for the entries of
the matrices entering the determinant representations for the
partition function $Z$ and for the generating functions $h_\rmv(z)$
and $h_\rmh(z)$, associated to the  vertical and horizontal boundary
correlation functions, respectively.

\subsection{The homogeneous partition function} Let us start with
the homogeneous partition function, $Z$, see \eqref{eq:ZhomN}. We
shall use the Cauchy formula to rewrite the entries of the matrix
inside the determinant entering representation \eqref{eq:ZofyN} as
contour integrals.

\begin{proposition}
  \label{prop:Zhom_contour}
  The homogeneous partition function  can be
  represented in terms of contour integrals as follows:
  \begin{equation}\label{eq:Zhom_contour}
     Z=C_2 [a(x)]^{L} \det A,
  \end{equation}
  where
  \begin{equation}\label{eq:C2}
    C_2:=(-1)^{NL+N(N+1)/2}\frac{\alpha^{M(L-2N)}}{\Delta^{(M-N)(L-N)}}
     \frac{x^{N(M-N+1)}}{(x-1)^{N(M+L-N)}}x^{\frac{L}{2}-N}
  \end{equation}
  and the $N\times N$ matrix $A$ has entries
  \begin{equation}\label{eq:Zhom_matrix}
    A_{ij}=
    \oint_{\mathcal{C}_0}\frac{(w-1)^{L-j-1}(w-\frac{1}{x})^{M-i+1}}{w^M}
    \frac{\rmd w}{2\pi\rmi}, \qquad i,j,=1,\dots,N.
  \end{equation}
   Here $\mathcal{C}_0$ is a small anticlockwise contour around the origin.
\end{proposition}

\begin{proof}
Recall expression \eqref{eq:ZhomN} for the homogeneous partition
function $Z$.  A generic element of the matrix entering this
determinant representation may be rewritten
  \begin{equation}
    \frac{1}{(L-i-j+1)!}\partial_x^{L-i-j+1}
    \frac{d(x)}{a(x)}=\oint_{\mathcal{C}_x}
    \frac{z^{M-N+1}}{(z-x)^{L-i-j+2}(z-1)^M}
  \frac{\rmd  z}{2\pi\rmi},
    \end{equation}
  where $i,j=1,\dots,N$.  We now perform the change of variable
\begin{equation}\label{eq:changeztow}
  z\to w=\frac{z-1}{z-x},
\end{equation}
that maps the pole at $z=x$ to infinity\footnote{We report here for
convenience the useful related formulae:
  \[
z=\frac{xw-1}{w-1},\qquad z-1=\frac{(x-1)w}{w-1},\qquad
z-x=\frac{x-1}{w-1},\qquad\rmd z=-\frac{(x-1)}{(w-1)^2}\rmd w.
  \]}. Note that such a change
of variable is sensible only for $x\not=1$. We obtain
\begin{equation}Z=C_2[a(x)]^L\det_{1\leq i,j\leq N}
  \left[-\oint_{\mathcal{C}_\infty}
  \frac{(w-1)^{L+N-i-j-1}(w-\frac{1}{x})^{M-N+1}}{w^M}
        \frac{\rmd  w}{2\pi\rmi}\right],
\end{equation}
with $C_2$ given bay \eqref{eq:C1}.  Note that the only poles of the
integrand are at infinity and at the origin.  The contour
$\mathcal{C}_{\infty}$ may thus be deformed and shrunk to a small
contour around the origin (modulo its orientation).  Finally, using
the symmetry properties of the determinant, or equivalently, a
suitable version of Andr\'eief's integration formula, the evaluation
of the determinant is unchanged when we switch an exponent $N-i$ from
the factor $(w-1)$ to the factor $(w-\frac{1}{x})$.
\end{proof}

\begin{remark}
  Representation \eqref{eq:Zhom_contour} may be equivalently viewed as
  a multiple integral representation. Indeed, extracting the integrals
  from the determinant we may rewrite $\det A$ in
  \eqref{eq:Zhom_contour} as follows:
  \begin{multline}\label{eq:EFP}
    \det A=\frac{1}{N!}\oint_{\mathcal{C}_0}\cdots\oint_{\mathcal{C}_0}
    \prod_{j=1}^N\frac{(w_j-1)^{L-N-1}(w_j-\frac{1}{x})^{M-N+1}}{w_j^M}
    \\\times
    \prod_{1\leq i<j \leq N}(w_j-w_i)^2
    \frac{\rmd^N w}{(2\pi\rmi)^N}.
  \end{multline}
  This expression has the form of the partition function of a random
  matrix model, and specifically, a triple Penner model. It is
  remarkably similar to the one worked out for the Emptiness Formation
  Probability of the six-vertex model with Domain Wall boundary
  conditions at its free-fermion point \cite{CP-07a}.  Note however
  that expression \eqref{eq:EFP}, at least in this form, is not
  directly amenable for an analytic treatment of its asymptotic
  behaviour in the scaling limit.
\end{remark}

\subsection{The vertical generating function $h_\rmv(z)$}
Let us now turn to the generating function $h_\rmv(z)$, for the
vertical boundary correlation function. As explained in
Section~\ref{subsec:vert_bcf}, this is closely related to, and built
on the partition function with one vertical inhomogeneity,
$Z_\rmv(y)$, see \eqref{eq:h_vert2}. We thus focus first on
$Z_\rmv(y)$. Proceeding along the lines of previous section, we obtain
the following result.

\begin{proposition}\label{prop:Zofy_contour}
The partition function with one vertical inhomogeneity can be
represented as follows:
  \begin{equation}\label{eq:Zofy_contour}
    Z_\rmv(y)=C_2[a(x)]^{L-1}a(y) (1-w_y)^N\det A_\rmv(y),
    \end{equation}
where the $N\times N$ matrix $A_\rmv(y)$ has entries
\begin{equation}\label{eq:Zofy_matrix}
    [A_{ij}(y)]_{ij}=
    \begin{cases}\displaystyle
     \oint_{\mathcal{C}_0}
     \frac{(w-1)^{L-j-1}(w-\frac{1}{x})^{M-i}}{w^M}
     \frac{\rmd w}{2\pi\rmi} &\qquad i\not=N,
    \\
    \displaystyle
    \oint_{\mathcal{C}_0}\frac{(w-1)^{L-j-1}(w-\frac{1}{x})^{M-N+1}}{w^M}
    \,\frac{1}{w-w_y}
    \frac{\rmd w}{2\pi\rmi} &\qquad i=N,
      \end{cases}
\end{equation}
with
\begin{equation}\label{eq:wofy}
    w_y:=\frac{1-y}{x-y}.
\end{equation}
The constant $C_2$ has been defined in \eqref{eq:C2}.
 \end{proposition}

\begin{proof}
Recall representation \eqref{eq:ZofyN} for the partition function
with one vertical inhomogeneity.  Concerning the elements of any but
the first column of the matrix entering this determinant
representation, the derivation provided above for the matrix $A$
entering the homogeneous partition function $Z$ still holds. Focussing
instead on the entries of the first column, we have
\begin{align}
  \sum_{k=0}^{\infty}
    \frac{(y-x)^k}{(L+k-i)!}\partial_x^{L+k-i}\frac{d(x)}{a(x)}&=
    \oint_{\mathcal{C}_x}\sum_{k=0}^\infty\left(\frac{y-x}{z-x}\right)^k
    \frac{z^{M-N+1}}{(z-x)^{L-i+1}(z-1)^M}
    \frac{\rmd  z}{2\pi\rmi}
  \\
  &=\oint_{\mathcal{C}_{x,y}}\frac{z^{M-N+1}}{(z-1)^M(z-x)^{L-i}(z-y)}
    \frac{\rmd  z}{2\pi\rmi},
\end{align}
where $\mathcal{C}_{x,y}$ is a contour enclosing both the poles at
$z=x$ and $z=y$. Note that a sufficient condition for the convergence
of the sum in the first integral is that $|y-x|<|z-x|$, which indeed
implies that $y$ must lie inside the contour $\mathcal{C}_x$.  Again
let us perform the change of variable \eqref{eq:changeztow}, which
maps the pole at $z=x$ to infinity, and the one at $z=y$ to $w_y$,
given by \eqref{eq:wofy}.  The integration contour is mapped to
$\mathcal{C}_{\infty,w_y}$, enclosing both such poles, and leaving out
only the pole at the origin. The contour $\mathcal{C}_{\infty,w_y}$
may thus be deformed and shrunk to a small contour around the origin,
and the first column of the matrix entering representation
\eqref{eq:ZofyN} may be rewritten
\begin{equation}\label{eq:contour2}
  \frac{x^{M-N+1}}{(x-1)^{M+L-i}}
    \oint_{\mathcal{C}_0}\frac{(w-1)^{L+N-i-2}(w-\frac{1}{x})^{M-N+1}}{w^M}
    \frac{1-w_y}{w-w_y}
    \frac{\rmd  w}{2\pi\rmi},
\end{equation}
with $i=1,\dots,N$, and   $w_y$ given by \eqref{eq:wofy}.

We thus have
\begin{equation}\label{eq:Zofy_DetB}
Z_\rmv(y)=C_2[a(x)]^{L-1}a(y)\det B_\rmv(y),
\end{equation}
where the $N\times N$ matrix  $B_\rmv(y)$ has entries
\begin{equation}\label{eq:Zofy_matrix2}
    [B_\rmv(y)]_{ij}=
    \begin{cases}\displaystyle
     \oint_{\mathcal{C}_0}
      \frac{(w-1)^{L-2}(w-\frac{1}{x})^{M-i+1}}{w^M}\ \frac{1-w_y}{w-w_y}\ 
    \frac{\rmd w}{2\pi\rmi} &\qquad j=1,
    \\
    \displaystyle
        \oint_{\mathcal{C}_0}\frac{(w-1)^{L-j-1}(w-\frac{1}{x})^{M-i+1}}{w^M}
    \frac{\rmd w}{2\pi\rmi} &\qquad j\not=1.
      \end{cases}
\end{equation}
Note that, just as in the homogeneous case, we have replaced
$(w-1)^{N-i}$ with $(w-\frac{1}{x})^{N-i}$ in the integrand, an
operation that does not affect the value of the determinant $\det
B_\rmv(y)$.

Let us now perform some row-column manipulations on the matrix
$B_\rmv(y)$, given in \eqref{eq:Zofy_matrix2}. First, we set
\begin{equation}
  M_{i1}(y):=[B_\rmv(y)]_{i1}
\end{equation}
and build recursively
\begin{equation}
  M_{ij}(y):=[B_\rmv(y)]_{ij}-\frac{1}{1-w_y}M_{i,j-1}(y),
\end{equation}
with $j=2,\dots,N$, in this order.
As a result,
\begin{equation}\label{eq:M}
M_{ij}(y)=\oint_{\mathcal{C}_0}\frac{(w-1)^{L-j-1}(w-\frac{1}{x})^{M-i+1}}{w^M}
\frac{1-w_y}{w-w_y}\frac{\rmd w}{2\pi\rmi},\qquad
i,j=1,\dots,N.
\end{equation}
Next, we take the following combination of consecutive rows of matrix $M(y)$:
\begin{equation}
  M_{ij}(y)\to [A_\rmv(y)]_{ij}:=
  \begin{cases}\displaystyle
    \frac{1}{1-w_y}
    \left[M_{ij}(y)+\left(\frac{1}{x}-w_y\right)M_{i+1,j}\right],
    &\qquad i\not=N,
    \\ \displaystyle
    \frac{1}{1-w_y}M_{ij}(y),&
    \qquad i=N.
    \end{cases}
\end{equation}
Clearly, $\det B_\rmv(y)=\det M(y)=(1-w_y)^N\det A_\rmv(y)$. Inserting into 
\eqref{eq:Zofy_DetB} yields \eqref{eq:Zofy_contour}.
\end{proof}

The manipulations to move the dependence on $y$ from the first column,
see \eqref{eq:Zofy_matrix2}, to the last row, see
\eqref{eq:Zofy_matrix}, although trivial, appear to simplify the
derivation of a log-gas representation for $Z_\rmv(y)$.

Let us discuss the behaviour of representation
\eqref{eq:Zofy_contour} in the homogeneous limit, $y\to x$, that
is $w_y\to\infty$. Due to the prefactor $(1-w_y)^N$, representation
seems to diverge in the limit. However, Taylor expanding the factor
$1/(w-w_y)$ in the integrand of entries in the last row, as follows,
\begin{equation}
\frac{1}{w-w_y}=-\sum_{k\geq 0} 
\frac{(w-\frac{1}{x})^{k}}{(w_y-\frac{1}{x})^{k+1}},
\end{equation}
it is easily seen that the $k$th term in the expansion of the last row
is proportional to the row $N-k-1$.  Consequently the first $N-1$
terms of the expansion, $k=0,1,\dots,N-2$, do not contribute to the
determinant.  The first non-vanishing contribution comes from the term
$k=N-1$, implying a factor $-(w_y-\frac{1}{x})^{-N}$, which, in the
homogeneous limit, modulo a sign $(-1)^{N-1}$, exactly cancels the
diverging prefactor. Higher order terms, with $k>N-1$, behave as
$w_y^{N-k-1}$, and vanish in the limit; we are thus left with the sole
$(N-1)$th term in the expansion. Permuting the last row with all
others to turn it into the first one, and relabeling indices, we
finally recover matrix \eqref{eq:Zhom_matrix} and expression
\eqref{eq:Zhom_contour} for $Z_\rmv(1)$.

Let us now come back to the main object of our interest, namely the
generating function $h_\rmv(z)$ for the vertical boundary correlation
function.  In Section~\ref{subsec:vert_bcf}, we have worked out
expression \eqref{eq:h_vert2}. Recalling representations
\eqref{eq:Zhom_contour} and \eqref{eq:Zofy_contour}, we may write
\begin{equation}
  h_\rmv(z)=\frac{a(y)}{a(x)}(1-w_y)^N
  \left(\frac{x}{y}\right)^{(M-1)/2}\frac{\det A_\rmv(y)}{\det A},
\end{equation}
which may be restated as follows.
\begin{proposition}\label{prop:hv_contour}
The generating function $h_\rmv(z)$ for the vertical boundary
correlation function may be represented as
\begin{equation}\label{eq:hvofz3}
    h_\rmv(z)=z^{M-N}(-w_y)^N\frac{\det A_\rmv(y)}{\det A}
\end{equation}
where variable $y$ and $w_y$ are related to $z$ as follows
\begin{equation}
  y = \frac{x}{x+(1-x)z},\qquad w_y=\frac{z}{x(z-1)},
\end{equation}
and the matrices $A$ and $A_\rmv(y)$ are given in
\eqref{eq:Zhom_matrix} and \eqref{eq:Zofy_matrix}, respectively.
\end{proposition}

It is easily verified that expression \eqref{eq:hvofz3} satisfies
$h(1)=1$.  Indeed, the value $z=1$ is obtained in the homogeneous
limit $y\to x$ (and thus $w_y\to \infty$), where $\det A_\rmv(y)\sim
(-1/w_y)^N\det A$, see above.
  
\subsection{The horizontal generating function $h_\rmh(z)$}

Let us now turn to the generating function $h_\rmh(z)$ for the
horizontal boundary correlation function.  As explained in
Section~\ref{subsec:horiz_bcf}, this is closely related, and built on
the partition function with one horizontal inhomogeneity, and the
homogeneous partition function $Z_{L,M-1,N}$, on a lattice with $M-1$,
rather than $M$, horizontal lines, see \eqref{eq:h_horiz_ofz}. We thus
focus first on these two quantities. Concerning $Z_\rmh(\xi)$,
proceeding as above, we obtain the following result.

\begin{proposition}\label{prop:Zofxi_contour}
  The partition function with one horizontal
  inhomogeneity, $Z_\rmh(\xi)$ may be represented as
  \begin{equation}\label{eq:Zofxi_contour}
    Z_\rmh(\xi)=C_2\left[a(x;\xi)\right]^L (1-w_\xi)^N
        \det A_\rmh(\xi),
    \end{equation}
where the
$N\times N$ matrix $A_\rmh(\xi)$ has entries
\begin{equation}\label{eq:Zofxi_matrix}
  [A_\rmh(\xi)]_{ij}=
  \begin{cases}\displaystyle
      -\oint_{\mathcal{C}_{\infty}}
      \frac{(w-1)^{L-j-2}(w-\frac{1}{x})^{M-i+1}}{w^{M-1}}\
    \frac{\rmd w}{2\pi\rmi},&j\not=N,
    \\
    \displaystyle
      -\oint_{\mathcal{C}_{\infty}} 
    \frac{(w-1)^{L-N-2}(w-\frac{1}{x})^{M-i+1}}{w^{M-1}}\,\frac{w-1}{w-w_\xi}\,
    \frac{\rmd w}{2\pi\rmi},& j=N, 
    \end{cases}
\end{equation}
with
\begin{equation}\label{eq:wofxi}
w_{\xi}:=\frac{\xi-1}{\xi-x}.
\end{equation}
The constant $C_2$ has been defined in \eqref{eq:C2}.
\end{proposition}
\begin{proof}
Recall expression \eqref{eq:Zofxi_detN} for the partition function
$Z_\rmh(\xi)$. We use the Cauchy formula to rewrite the entries of the
matrix appearing therein as follows:
\begin{equation}
  \frac{1}{(L-i-j+1)!}\partial_x^{L-i-j+1}\frac{d(x;\xi)}{a(x;\xi)}=
  \oint_{\mathcal{C}_x}
  \frac{z^{M-N+1}}{(z-1)^{M-1}(z-\xi)(z-x)^{L-i-j+2}}
  \frac{\rmd z}{2\pi\rmi}.
\end{equation}
Next we perform the usual change of variable \eqref{eq:changeztow},
yielding
\begin{equation}
    -\frac{x^{M-N+1}}{(x-1)^{M+L-i-j+1}} \frac{1-x}{\xi-x}
    \oint_{\mathcal{C}_\infty}
    \frac{(w-1)^{L+N-i-j-1}(w-\frac{1}{x})^{M-N+1}}{w^{M-1}(w-w_\xi)}
  \frac{\rmd w}{2\pi\rmi},
\end{equation}
with $w_\xi$ given by \eqref{eq:wofxi}.  Next, just as for the
homogeneous case, above, the evaluation of the determinant is
unaffected by the replacement $(w-1)^{N-i} \to (w-\frac{1}{x})^{N-i}$
in the last integrand.  Summing up, we have
\begin{equation}\label{eq:Zofxi_detB}
  Z_\rmh(\xi)=C_2\left[a(x;\xi)\right]^L \det B_\rmh(\xi),
\end{equation}
where the $N\times N$ matrix $B_\rmh(\xi)$ has entries
\begin{equation}
  [B_\rmh(\xi)]_{ij}= - \oint_{\mathcal{C}_\infty}
  \frac{(w-1)^{L-j-1}(w-\frac{1}{x})^{M-i+1}}{w^{M-1}}\,
  \frac{1-w_\xi}{w-w_\xi} \frac{\rmd w}{2\pi\rmi},\qquad
  i,j=1,\dots,N.
\end{equation}
We now build, by linear combination of consecutive columns, the
matrix
\begin{equation}
    [A^h(\xi)]_{ij}:=
    \begin{cases}\displaystyle
      \frac{[B_\rmh(\xi)]_{ij}}{1-w_\xi} +[B_\rmh(\xi)]_{i,j+1}
      & \qquad j=1,\dots,N-1,\\
      \displaystyle
       \frac{[B_\rmh(\xi)]_{ij}}{1-w_\xi}  & \qquad j=N,
    \end{cases}
\end{equation}
obtaining \eqref{eq:Zofxi_matrix}. Clearly, $\det
B_\rmh(\xi)=(1-w_\xi)^N \det A^h(\xi)$, and \eqref{eq:Zofxi_contour}
follows.
\end{proof}

Let us check that, in the homogeneous limit $\xi\to 1$, expression
\eqref{eq:Zofxi_contour} actually reproduces \eqref{eq:Zhom_contour}.
Note that as $\xi\to 1$, with $x\not=1$, as assumed when performing
the change of variable \eqref{eq:changeztow}, one has $w_\xi\to 0$.
The prefactor in front of the determinant has therefore the correct
limit. Concerning the matrix $A_\rmh(\xi)$ defined in
\eqref{eq:Zofxi_matrix}, the factor $1/(w-w_\xi)$ tends to $1/w$ in
the $\xi\to 1$ limit, and one may deform the integration contour to
$\mathcal{C}_0$ in all entries. Also, $[A_\rmh(1)]]_{iN}= A_{iN}$, with
$i=1,\dots,N$, for the entries of the last column.  Concerning the
first $N-1$ columns, entries $[A_\rmh(1)]_{ij}$ in
\eqref{eq:Zofxi_matrix}, are missing a factor $(w-1)/w$ with respect
to entries $A_{ij}$ in \eqref{eq:Zhom_matrix}. However, by setting
$A_{iN}:=[A_\rmh(1)]_{iN}$, and building recursively
$A_{ij}=[A_\rmh(1)]_{ij}-A_{i,j+1}$, with $j=N-1,\dots,1$, in this
order, one indeed recovers expression \eqref{eq:Zhom_matrix}. In other
words, $\det A_\rmh(1)=\det A$, as it should.

Let us also emphasize the strong similarity in the contour integral
representation for $Z_\rmv(y)$ and $Z_\rmh(\xi)$, the main difference being
in the position of the pole at $w_y$ or $w_\xi$ with respect to the
integration contour.

Another essential ingredient entering the horizontal generating
function $h_\rmh(z)$ is the homogeneous partition function
$Z_{L,M-1,N}$, that is on a lattice with $M-1$, rather than $M$,
horizontal lines, see \eqref{eq:h_horiz_ofz}. In principle we already
have the representation provided in
Proposition~\ref{prop:Zhom_contour}, but in order to suitably combine
the two determinants entering expression \eqref{eq:h_horiz_ofz} we
need a different one.

\begin{proposition}
The homogeneous partition function $Z_{L,M-1,N}$, for the model on a
lattice with $M-1$ horizontal lines, can be represented as follows:
\begin{equation}\label{eq:Z_Mm1}
  Z_{L,M-1,N}=\frac{\Delta^{L-N}x^{L/2-N}}{\alpha^{L-2N}(x-1)^{L-N}}
  C_2[a(x)]^L\det B
\end{equation}
where the $N\times N$ matrix $B$ has entries
\begin{equation}\label{eq:ZMm1_matrix}
    B_{ij}=
  \begin{cases}\displaystyle
      -\oint_{\mathcal{C}_{\infty}}
      \frac{(w-1)^{L-j-2}(w-\frac{1}{x})^{M-i+1}}{w^{M-1}}
    \frac{\rmd w}{2\pi\rmi},&\qquad j\not=N,
    \\
    \displaystyle
      -\oint_{\mathcal{C}_{\infty}} 
      \frac{(w-1)^{L-N-2}(w-\frac{1}{x})^{M-i+1}}{w^{M-1}}
      \frac{w-1}{w-\frac{1}{x}}
    \frac{\rmd w}{2\pi\rmi},&  \qquad j=N,
  \end{cases}
\end{equation}
The constant $C_2$ has been defined in \eqref{eq:C2}.
\end{proposition}
\begin{proof}
Our starting point is Proposition~\ref{prop:Zhom_contour}, where we
replace everywhere $M$ with $M-1$. We have
\begin{equation}
  C_2\to \frac{\Delta^{L-N}(x-1)^N}{\alpha^{L-2N}x^N}C_2
\end{equation}
and
\begin{equation}
a(x)\to  \frac{\sqrt{x}}{x-1}a(x),
\end{equation}
which readily gives the prefactor in \eqref{eq:Z_Mm1}.  Also, it
follows from expression \eqref{eq:Zhom_matrix} that
\begin{equation}
  A_{ij}\to M_{ij}=-\oint_{\mathcal{C}_\infty}
  \frac{(w-1)^{L-j-1}(w-\frac{1}{x})^{M-i}}{w^{M-1}} \frac{\rmd
    w}{2\pi\rmi},\qquad i,j=1,\dots,N.
\end{equation}
Let us build, by linear combination of consecutive columns, the matrix
\begin{equation}
   B_{ij}:=\begin{cases}
   M_{ij}+\left(1-\frac{1}{x}\right)M_{i,j+1}, & \qquad j=1,\dots,N-1,
   \\
    M_{ij},  & \qquad j=N,
   \end{cases}
\end{equation}
Clearly, $\det B=\det M$, and entries of the matrix
$B$ are given by \eqref{eq:ZMm1_matrix}.
\end{proof}

We may now turn to the generating function
$h_\rmh(z)$, for the horizontal boundary correlation function.
\begin{proposition}\label{prop:hh_ofz}
The generating function for the horizontal boundary correlation
function may be represented as
\begin{equation}\label{eq:hh_ofz}
  h_\rmh(z)=z^{L-N}\frac{\det D_\rmh(\xi)}{\det A},
\end{equation}
where the variables $z$ and $\xi$ are related by 
\begin{equation}
\xi=x+z(1-x).
  \end{equation}
The matrix $D_\rmh(\xi)$ has entries
\begin{equation}\label{eq:hh_entries}
[D_\rmh(\xi)]_{ij}=
  \begin{cases}\displaystyle
      -\oint_{\mathcal{C}_{\infty}}
      \frac{(w-1)^{L-j-2}(w-\frac{1}{x})^{M-i+1}}{w^{M-1}}\ \frac{\rmd
        w}{2\pi\rmi},&\qquad j\not= N, \\ \displaystyle
      -\oint_{\mathcal{C}_{\infty}}
      \frac{(w-1)^{L-N-1}(w-\frac{1}{x})^{M-i}}{w^{M-1}}
      \,\frac{w-\tilde{w}_\xi}{w-w_\xi}\,
      \frac{\rmd w}{2\pi\rmi},& \qquad j=N,
    \end{cases}
\end{equation}
with
\begin{equation}
w_\xi:=\frac{\xi-1}{\xi-x},\qquad
\tilde{w}_\xi:=\frac{1-(1-x)w_\xi}{x}.
\end{equation}
The matrix $A$ has been defined in  \eqref{eq:Zhom_matrix}.
  \end{proposition}
\begin{proof}
Recall expression \eqref{eq:h_horiz_ofz} for the generating
function $h_\rmh(z)$. Inserting \eqref{eq:H_LmNp1}, we have
\begin{equation}\label{eq:h_horizofz2} 
  h_\rmh(z)=\frac{1}{\xi Z}\left[\xi^{L/2} Z_\rmh(\xi)+(\xi-1) 
    \left(\frac{\alpha}{\Delta}\frac{x-\xi}{\sqrt{x}}\right)^{L-N}
    \left(\frac{\sqrt{x}}{\alpha}\right)^N Z^{(M-1)}\right].
\end{equation}
Inserting representations \eqref{eq:Zofxi_contour} and
\eqref{eq:Z_Mm1} for $Z_\rmh(\xi)$, and $Z^{(M-1)}$, respectively, we
obtain
\begin{equation}
  h_\rmh(z)=\frac{1}{(1-w_\xi)^{L-N}}\frac{1}{\det A}
    \left[\frac{1}{\xi}\det A_\rmh(\xi)+\frac{\xi-1}{\xi}\det B\right].
\end{equation}
Since the two matrices $A_\rmh(\xi)$ and $B$ differ only in
their last column, see \eqref{eq:Zofxi_matrix} and
\eqref{eq:ZMm1_matrix}, respectively, 
using the  identity
\begin{equation}
  \frac{1}{\xi}\frac{1}{w-w_\xi}+\frac{\xi-1}{\xi}\frac{1}{w-\frac{1}{x}}
  =\frac{1}{w-\frac{1}{x}}\frac{w-\tilde{w}_\xi}{w-w_\xi},
\end{equation}
we may write \eqref{eq:hh_ofz} where matrix $D_\rmh(\xi)$ has entries given by
\eqref{eq:hh_entries}.
\end{proof}

Let us discuss the homogeneous limit, $\xi\to 1$, of expression
\eqref{eq:hh_ofz}. In this limit, we have $w_\xi\to 0$, and
$\tilde{w}_\xi\to 1/x$, and for all entries,
$[D_\rmh(1)]_{ij}=[A_\rmh(1)]_{ij}$.  Since, as shown above, $\det
A_\rmh(1)=\det A$, it follows that $h_\rmh(1)=1$, as expected.

\section{Discrete log-gas representations}

In this section we provide some discrete log-gas representation for
the homogeneous partition function $Z$, and for the generating
functions $h_\rmv(z)$ and $h_\rmh(z)$. The derivations are similar in
spirit to those worked out in \cite{P-13,CPS-19}.

\subsection{The homogeneous partition function}\label{sub:Zhom_log}
Let us first analyse the case of the homogeneous partition function
$Z$.  It appears that the integrals entering the representation given
in Proposition~\ref{prop:Zhom_contour} may be evaluated
explicitely. Here we drop the simple prefactor $C_2[a(x)]^L$ in
\eqref{eq:Zhom_contour}, and focus on the sole determinant $\det A$,
which will be the relevant quantity for our purposes below. The
following holds.
\begin{proposition}\label{prop:Zhom_log}
  The quantity $\det A$ defined in Proposition~\ref{prop:Zhom_contour}
  may be rewritten as 
  \begin{equation}\label{eq:Zhom_log}
    \det A= C_3\tau,
  \end{equation}
where
\begin{equation}\label{eq:C3}
        C_3:=(-1)^{NL-N(N+1)/2}\frac{1}{N!}
        \prod_{i=1}^N\frac{(L-i-1)!}{(L-2)!}\frac{(M-i+1)!}{(M-1)!}
x^{N(N-3)/2}
\end{equation}
and
\begin{equation}\label{eq:Zhom_tau}
    \tau:=\sum_{m_1,\dots,m_N=0}^{\tilde{m}}\prod_{i=1}^{N}\mu(m_i)
    \prod_{1\leq     i<j\leq N}(m_j-m_i)^2.
\end{equation}
The discrete measure
\begin{equation}\label{eq:measure}
\mu(m):=\binom{L-2}{m}\binom{M-1}{m}\frac{x^{-m}}{m+1}
\end{equation}
has support on the interval $[0,\tilde{m}]$, with
$\tilde{m}:=\min{(L-2,M-1)}$.
\end{proposition}

\begin{proof}
Let us recall Proposition~\ref{prop:Zhom_contour} and focus on a
generic entry $A_{ij}$. We apply identity \eqref{eq:useful_id1},
with $a=L-j-1$, $b=M-i+1$, and $c=M$, and obtain
\begin{equation}\label{eq:Aij_sum}
  A_{ij}=(-1)^{L-i-j+1}x^{i-2}\sum_{m\geq 0}
  \binom{L-j-1}{m}\binom{M-i+1}{M-m-1}x^{-m}.
\end{equation}
Note that the first binomial coefficient actually vanishes for
$m>L-j-1$, and \emph{a fortiori} for $m>L-2$. It follows that the
upper limit of the sum may be replaced with
$\tilde{m}:=\min{(L-2,M-1)}$.  We now rewrite the first binomial
coefficient as
\begin{equation}\label{eq:id_binom1}
  \binom{L-j-1}{m} =\frac{(L-j-1)!}{(L-2)!}
  \binom{L-2}{m}(L-m-2)_{j-1},
\end{equation}
where $q_n:=q!/(q-n)!=q(q-1)\dots(q-n+1)$ denotes the falling
factorial, and the second one as 
\begin{equation}\label{eq:id_binom2}
  \binom{M-i+1}{M-m-1}
  =\frac{(M-i+1)!}{(M-1)!}\binom{M-1}{m}\frac{1}{m+1}(m+1)_{i-1}.
\end{equation}
We may thus write
\begin{equation}\label{eq:atildedef}
  A_{ij} =(-1)^{L-i-j+1}x^{i-2}\frac{(M-i+1)!}{(M-1)!}\frac{(L-j-1)!}{(L-2)!}
  \tilde{A}_{ij},
\end{equation}
where
\begin{equation}\label{eq:Atij}
  \tilde{A}_{ij}=\sum_{m= 0}^{\tilde{m}}
  \mu(m)  (m+1)_{i-1}(L-m-2)_{j-1},
\end{equation}
and  the discrete measure $\mu(m)$ has been defined in
\eqref{eq:measure}. Clearly,
\begin{equation}\label{eq:A_Atilde}
  \det A=(-1)^{N(L-N)}x^{N(N-3)/2}
  \prod_{i=1}^N\frac{(L-i-1)!(M-i+1)!}{(L-2)!(M-1)!}
  \det\tilde{A}.
  \end{equation}

Let us now focus on $\det \tilde{A}$: we observe that the two terms
$(m+1)_{i-1}$ and $(-1)^{j-1} \cdot (L-m-2)_{j-1}$ appearing in
\eqref{eq:Atij} are monic polynomials in $m$ of degrees $i-1$ and
$j-1$, respectively. Thus, performing standard row/column
manipulations, and next extracting the sum from the determinant, we
have
\begin{align}\label{eq:detAt}\begin{split}
  \det\tilde{A}&=(-1)^{N(N-1)/2}\det_{1\leq i,j\leq N}\sum_{m=0}^{\tilde{m}}
 \mu(m) m^{i+j-2}
  \\
  &=\frac{(-1)^{N(N-1)/2}}{N!}\sum_{m_1,\dots,m_N=0}^{\tilde{m}}\,
  \prod_{k=1}^{N}\mu(m_k) \prod_{1\leq
    l<k\leq N}(m_k-m_l)^2.
  \end{split}
\end{align}
Inserting this last expression into \eqref{eq:A_Atilde}, we readily
recover \eqref{eq:Zhom_log}-\eqref{eq:Zhom_tau}.
\end{proof}

\begin{remark}
The entries of matrix $\tilde{A}$ may be expressed in terms of the
hypergeometric function. In particular, from \eqref{eq:Atij} we easily
recognize that
\begin{equation}
  \tilde{A}_{11}=\Fhyper{-L+2, -M+1}{2}{\frac{1}{x}}.
\end{equation}
Moreover we have
\begin{equation}
  (x\partial_x)^l\Fhyper{-L+2, -M+1}{2}{\frac{1}{x}}
  =\sum_{m=0}^{\tilde{m}}(-m)^l\mu(m).
\end{equation}
We may thus write, see \eqref{eq:detAt},  
\begin{equation}\label{eq:Zhom_2F1}
   \det\tilde{A}=(-1)^{N(N-1)/2} \det_{1\leq i,j\leq N} \left[
     (x\partial_x)^{i+j-2}\Fhyper{-L+2, -M+1}{2}{\frac{1}{x}}\right].
\end{equation}
Representation \eqref{eq:Zhom_2F1} was first proposed in \cite{BP-24},
see Eq.~(2.6) therein, basing on the fact that both representations
\eqref{eq:ZhomN} and \eqref{eq:Zhom_2F1} solved the same equation,
namely the sixth Painlev\'e equation in its $\sigma$-form, and had the
same large-$x$ asymptotic expansion.
\end{remark}

The derivation of representation \eqref{eq:Zhom_tau} proposed here is
significantly simpler and shorter than the original one proposed in
\cite{BP-24}. Moreover, it may be extended quite directly to the
non-homogeneous cases.  The scaling limit of the free-energy of the
discrete log-gas defined by \eqref{eq:Zhom_tau} has been evaluated in
\cite{CMP-25}.

\subsection{The vertical generating function}\label{sub:hv_log}

Let us now turn to the generating function for the vertical boundary
correlation function, $h_\rmv(z)$, defined in \eqref{eq:h_vert}. It
may be rewritten as the one-point function of a discrete log-gas.
\begin{theorem}\label{prop:hv_log}
The generating function for the vertical boundary correlation function
may be represented as
\begin{equation}\label{eq:hv_log}
  h_\rmv(z)=z^{M-N}\frac{\tau_\rmv(y)}{\tau}
    \end{equation}
where
\begin{equation}\label{eq:hv_tau}
     \tau_\rmv(y):= \sum_{m_1,\dots,m_N=0}^{\tilde{m}}
    \prod_{i=1}^N\mu_\rmv(m_i)\prod_{1\leq i<j\leq
      N}(m_j-m_i)^2\oint_{C_{m_1,\dots,m_N}}
    \frac{g_\rmv(t,y)}{\prod_{j=1}^N(t-m_j)}\frac{\rmd t}{2\pi\rmi}
\end{equation}
with
\begin{equation}\label{eq:gv}
  g_\rmv(m;y):=\frac{(-M+m+1)^{(N-1)}}{(m+1)(M)_{N-1}}
  \sum_{k=0}^{M-N}\frac{(-M+N+m)^{(k)}}{(m+2)^{(k)}}(xw_y)^{-k}.
\end{equation}
The discrete measure
\begin{equation}\label{eq:hv_measure}
  \mu_\rmv(m):=\binom{L-2}{m}\binom{M-1}{m}x^{-m}
\end{equation}
has support on the interval $[0,\tilde{m}]$, with
$\tilde{m}:=\min{(L-2,M-1)}$.  The quantity $\tau$ has been defined in
\eqref{eq:Zhom_tau}. The relation between variables $z$, $y$, and
$w_y$ has been given in Proposition~\ref{prop:hv_contour}.
\end{theorem}
\begin{proof}
Recall Proposition ~\ref{prop:hv_contour}. We need to evaluate the
term $\det A_\rmv(y)$ in expression \eqref{eq:hvofz3}. To start with,
we observe that the dependence on $y$ of matrix $A_\rmv(y)$, see
\eqref{eq:Zofy_matrix}, is only through the entries of the last
row. As for the entries of any row but the last one, they are similar
in form to those entering the homogeneous partition function (note
however the shift $i\to i+1$), and may be treated along the same
lines. Specifically, applying identity \eqref{eq:useful_id1}, with
$a=L-j-1$, $b=M-i$, and $c=M$, we obtain
\begin{equation}
  [A_\rmv]_{ij}=(-1)^{L-i-j}x^{i-1}\sum_{m\geq 0}
  \binom{L-j-1}{m}\binom{M-i}{M-m-1}x^{-m}.
\end{equation}
We now rewrite the first binomial coefficient as in \eqref{eq:id_binom1}
and the second one as
\begin{equation}\label{eq:id_binom3}
  \binom{M-i}{M-m-1}=\frac{(M-i)!}{(M-1)!}
  \binom{M-1}{m}(m)_{i-1},
\end{equation}
obtaining, for $i=1,\dots,N-1$,
\begin{equation}
  [A_\rmv(y)]_{ij}=(-1)^{L-i-j}x^{i-1}\frac{(M-i)!}{(M-1)!}
  \frac{(L-j-1)!}{(L-2)!}\sum_{m=0}^{\tilde{m}}\mu_\rmv(m)(m)_{i-1}(L-m-2)_{j-1},
\end{equation}
where the discrete measure $\mu_\rmv(m)$ has been defined in
\eqref{eq:hv_measure}.  

As for the last row, $i=N$, of the matrix $A_\rmv(y)$, see
\eqref{eq:Zofy_matrix}, we first Taylor-expand the factor $1/(w-w_y)$
entering the integrand in $[A_\rmv(y)]_{Nj}$ in powers of $w/w_y$,
obtaining
\begin{equation}
  [A_\rmv(y)]_{Nj}=-\sum_{k\geq 0}\frac{1}{w_y^{k+1}} 
  \oint_{\mathcal{C}_0}\frac{(w-1)^{L-j-1}(w-\frac{1}{x})^{M-N+1}}{w^{M-k}}
  \frac{\rmd w}{2\pi\rmi}.
\end{equation}
Note that the residue at the origin vanishes for $k>M-1$.  Also, it
may be shown that the $k$th term, with $k=0,\dots,N-2$, of the
expansion of $[A_\rmv(y)]_{Nj}$ may be expressed as a combination of
previous rows. As a result, the first $N-1$ terms of the expansion of
the determinant $\det A_\rmv(y)$ vanish.  It follows that, without
altering the determinant, we may modify the entries of the last row as
follows:
\begin{equation}
[A_\rmv(y)]_{Nj}\ \to\  -\sum_{k=0}^{M-N}\frac{1}{w_y^{k+N}} 
  \oint_{\mathcal{C}_0}\frac{(w-1)^{L-j-1}(w-\frac{1}{x})^{M-N+1}}{w^{M-N-k+1}}
  \frac{\rmd w}{2\pi\rmi},
\end{equation}
where we dropped the first $N-1$ terms in the sum, and shifted $k\to
k+N-1$.  Applying identity \eqref{eq:useful_id1}, with $a=L-j-1$,
$b=M-N+1$, and $c=M-N-k+1$, we obtain
\begin{multline}
  \label{eq:ANj_sum}
  [A_\rmv(y)]_{Nj}\to-\sum_{k=0}^{M-N}\frac{1}{w_y^{k+N}}(-1)^{L-j-k}x^{-k-1}
  \\ \times \sum_{m\geq 0}
  \binom{L-j-1}{m}\binom{M-N+1}{M-N-k-m}x^{-m}.
\end{multline}
Let us rewrite the first binomial coefficient as in \eqref{eq:id_binom1}
and the second one as
\begin{multline}\label{eq:id_binom4}
  \binom{M-N+1}{M-N-k-m}=M
  \binom{M-1}{m}\frac{(M-m-1)_{N-1}}{(m+1)(M)_{N-1}}
  \\\times
  \frac{(-1)^k(-M+N+m)^{(k)}}{(m+2)^{(k)}},
\end{multline}
where $(m)^{(k)}=m(m+1)\cdots(m+k-1)$ denotes the rising factorial.
Inserting into \eqref{eq:ANj_sum}, and inverting the order of summations,
we obtain
\begin{equation}
  [A_\rmv(y)]_{Nj}\ \to\ \frac{1}{w_y^N}\frac{M(L-j-1)!}{(L-2)!}
  \frac{(-1)^{L-N-j}}{x}\sum_{m=0}^{\tilde{m}}\mu_\rmv(m)(L-m-2)_{j-1}g_\rmv(m;y),
\end{equation}
where the measure $\mu_\rmv(m)$ and the function $g_\rmv(m;y)$ have
been defined in \eqref{eq:hv_measure} and \eqref{eq:gv}, respectively.

Proceeding along the lines of Section~\ref{sub:Zhom_log}, we introduce
 the matrix $\tilde{A}_\rmv(y)$, with entries
\begin{equation}\label{eq:Btijy}
  [\tilde{A}_(y)]_{ij}= \begin{cases}
    \displaystyle
    \sum_{m=0}^{\tilde{m}}\mu_\rmv(m)(m)_{i-1}(L-m-2)_{j-1}&\qquad i\not=N,
    \\
   \displaystyle
         \sum_{m=0}^{\tilde{m}}\mu_\rmv(m)g_\rmv(m,y)(L-m-2)_{j-1}&\qquad i=N.
    \end{cases}
\end{equation}
We have
\begin{equation}
  \det A_\rmv(y)=\frac{1}{(-w_y)^N}(-1)^{N(L-N)}x^{N(N-3)/2}
  \prod_{i=1}^{N}\frac{(L-i-1)!}{(L-2)!}
  \frac{(M-i+1)!}{(M-1)!}\det\tilde{A}_\rmv(y)
\end{equation}
and
\begin{multline}
  \det\tilde{A}_\rmv(y)=(-1)^{N(N-1)/2}
  \sum_{m_1,\dots,m_N=0}^{\tilde{m}}\prod_{j=i}^N\mu_\rmv(m_i)
  \prod_{1\leq i<j\leq N}(m_j-m_i)
  \\ \times
  \prod_{i=1}^{N-1}(m_i)^{i-1}g_\rmv(m_N,y),
\end{multline}
or, in terms of a contour integral,  see Appendix \ref{app:antisym},
\begin{multline}
   \det
  \tilde{A}_\rmv(y)=\frac{(-1)^{N(N-1)/2}}{N!}
  \sum_{m_1,\dots,m_N=0}^{\tilde{m}}\ \prod_{i=1}^N\mu_\rmv(m_i)\prod_{1\leq i<j\leq N}
  (m_j-m_i)^2
    \\
    \times \oint_{\mathcal{C}_{m_1,\dots,m_N}}\frac{g_\rmv(t;y)}{
      \prod_{j=1}^N (t-m_j)}\frac{\rmd t}{2\pi\rmi}.
\end{multline}
Summing up, the determinant of the matrix $A_\rmv(y)$ may be
rewritten as
\begin{equation}
    \det A_\rmv(y)=\frac{C_3}{(-w_y)^N}\tau_\rmv(y).
\end{equation}
Inserting it, together with the analogous expression worked out for
$\det A$, see \eqref{eq:Zhom_log}, into \eqref{eq:hvofz3} yields
\eqref{eq:hv_log}.
\end{proof}

We  mention  for completeness that the function $g_\rmv(m;y)$ may be
expressed as a hypergeometric polynomial,
\begin{equation}
  g_\rmv(m;y)=(-1)^{N-1}\frac{(M-m-1)_{N-1}}{(m+1)(M)_{N-1}}
  \Fhyper{-M+N+m,\ \ 1}{m+2}{\frac{1}{xw_y}}.
\end{equation}
Clearly, $g_\rmv(m;y)$, and hence $\tau_\rmv(y)$, are both polynomials
of degree $M-N$ in the variable $1/(xw_y)$, that is in the variable
$(z-1)/z$. It follows from \ref{eq:hv_log} that the generating
function $h_\rmv(y)$ is a polynomial of degree $M-N$ in the variable
$z$, in agreement with its definition, see\eqref{eq:h_vert}.

\subsection{The horizontal generating function}
We now turn to the generating function $h_\rmh(z)$ for the horizontal
boundary correlation function, defined in \eqref{eq:h_horiz}, and
provide for it a discrete log-gas representation.

\begin{theorem}\label{prop:hh_log}
The generating function for the horizontal boundary correlation
function may be represented as
\begin{equation}\label{eq:hh_log}
h_\rmh(z) =z^{L-N} \frac{\tau_\rmh(\xi)}{\tau}
  \end{equation}
where
\begin{equation}\label{eq:hh_tau}
  \tau_\rmh(\xi):=\sum_{m_1,\dots,m_N=-1}^{\tilde{m}}
  \prod_{i=1}^N  \mu_\rmh(m_i)\prod_{1\leq i<j\leq N}(m_j-m_i)^2
  G_\rmh(m_1,\dots,m_N).
\end{equation}
Here
\begin{equation}\label{eq:hh_G}
  G_\rmh(m_1,\dots,m_N):=\sum_{k=1}^N\prod_{\substack{i=1 \\ i\not=k}}^N
  \frac{m_i(m_i+1)}{m_i-m_k}g_\rmh(m_k;\xi),
\end{equation}
where
\begin{equation}\label{eq:hh_g}
g_\rmh(m;\xi):=\frac{(L-m-2)_{N-1}}{(L-1)^NM^N(L-2)_{N-1}}
  \left[ (m+1)f_0+\sum_{k=1}^{L-N}\frac{(-L+N+m+1)^{(k)}}{(m+2)^{(k-1)}}f_k\right],
\end{equation}
with
\begin{equation}\label{eq:hh_fk}
  f_0=1,\qquad \qquad f_k=\frac{w_\xi^k}{x}+(1-x)
  \sum_{l=1}^{k-1}\frac{w_\xi^l}{x^{k-l+1}},\qquad k\geq 1.
  \end{equation}
The discrete measure
\begin{equation}\label{eq:hh_measure}
  \mu_\rmh(m):=\binom{L-1}{m+1}\binom{M}{m+1}x^{-m}
\end{equation}
has support on the interval $[-1,\tilde{m}]$, with
$\tilde{m}:=\min{(L-2,M-1)}$. The quantity $\tau$ has been defined in
\eqref{eq:Zhom_tau}. The relation between variables $z$, $w_\xi$, and
$\xi$ has been given in Proposition~\ref{prop:hh_ofz}.
\end{theorem}

\begin{proof}
Recall Proposition~\ref{prop:hh_ofz}. We need to evaluate the term
$\det D_\rmh(\xi)$ appearing in \eqref{eq:hh_ofz}.  To start with, we
observe that the dependence on $\xi$ of the matrix $D_\rmh(\xi)$ is
only through the entries in the last column, see
\eqref{eq:hh_entries}.  As for the entries of any column but the last
one, they are similar in form to those entering the homogeneous
partition function, see \eqref{eq:Zhom_matrix}, modulo some shifts in
the exponents, and may be treated along the same lines.

But let us consider first the entries of the last column,
$[D_\rmh(\xi)]_{iN}$, see \eqref{eq:hh_entries}. Note that the
integration contour is now around the point at infinity. Let us focus
on the factor
\begin{equation}
f(w):=\frac{w-\tilde{w}_\xi}{(w-\frac{1}{x})(w-w_\xi)}
\end{equation}
in the integrand. Its behaviour at infinity, $f(w)\sim 1/w$, suggests
to write the expansion
\begin{equation}\label{eq:hh_expansion}
f(w)=\sum_{k\geq 0}\frac{f_k}{w^{k+1}}.
\end{equation}
A straightforward calculation yields expression \eqref{eq:hh_fk} for
the coefficients $f_k$. Let us insert expansion
\eqref{eq:hh_expansion} into the integral in \eqref{eq:hh_entries}. We
obtain
\begin{equation}
  [D_\rmh(\xi)]_{iN}=-\sum_{k=0}^{L-N}f_k \oint_{\mathcal{C}_\infty}
    \frac{(w-1)^{L-N-1}(w-\frac{1}{x})^{M-i+1}}{w^{M+k}}
    \frac{\rmd w}{2\pi\rmi},
\end{equation}
where we have dropped terms with $k>L-N$, for which the integral vanishes.
We may now deform the contour of integration to $\mathcal{C}_0$, and use
identity \eqref{eq:useful_id1}, obtaining
\begin{multline}
  [D_\rmh(\xi)]_{iN}=(-1)^{L-N-i+1}x^{i-2}\sum_{k=0}^{L-N}(-x)^k f_k
  \\\times
  \sum_{m\geq 0}
  \binom{L-N-1}{m}\binom{M-i+1}{M+k-m-1}x^{-m}.
\end{multline}
Shifting the summation index  $m\to m+k$, this becomes
\begin{multline}\label{eq:D_iN}
  [D_\rmh(\xi)]_{iN}=(-1)^{L-N-i+1}x^{i-2}\sum_{k=0}^{L-N}(-1)^k f_k
  \\\times
  \sum_{m\geq -1}
  \binom{L-N-1}{m+k}\binom{M-i+1}{M-m-1}x^{-m},
\end{multline}
where we have set the lower bound of the sum over $m$, in principle
equal to $-k$, to $-1$, since the summand anyway vanishes for
$m<i-2$, and  even more so for $m<-1$.

We now rewrite the first binomial coefficient as
\begin{equation}\label{eq:id_binom5}
  \binom{L-N-1}{m+k}=\frac{(L-1)!}{m!(L-m-2)!}
  \frac{(L-m-2)_{N-1}}{(L-1)_{N}}
  \frac{(-1)^k(-L+N+m+1)^{(k)}}{(m+1)^{(k)}}
\end{equation}
and the second one as
\begin{equation}\label{eq:id_binom6}
\binom{M-i+1}{M-m-1}=\frac{(M-i+1)!}{M!}\binom{M}{m+1}(m+1)_{i-1}.
\end{equation}
Inserting into \eqref{eq:D_iN} and inverting the two sums, we have
\begin{multline}
  [D_\rmh(\xi)]_{iN}=(-1)^{L-N-i+1}x^{i-2}\frac{(L-1)^{N-1}M^N(M-i+1)!}{M!}
  \\\times
  \sum_{m=-1}^{\tilde{m}}\mu_\rmh(m)(m+1)_{i-1}g_\rmh(m;\xi),
  \end{multline}
where the function $g_\rmh(m;\xi)$ and the measure $\mu_\rmh(m)$ have
been defined in \eqref{eq:hh_g} and \eqref{eq:hh_measure}, respectively.

We now turn to the entries of all columns but the last one. Recall the
integral expressions \eqref{eq:hh_entries}. Applying
\eqref{eq:useful_id1}, we obtain
\begin{equation}
  [D_\rmh(\xi)]_{ij}=(-1)^{L-i-j+1}x^{i-2}
  \sum_{m=1}^{\tilde{m}}
  \binom{L-j-2}{m-1}\binom{M-i+1}{M-m-1}x^{-m},
    \qquad j\not=N,
\end{equation}
where we have shifted $m\to m-1$ for later convenience. Note that the
summand vanishes for $m>\min{(L-j-1,M-1)}$, and even more so for
$m>\tilde{m}=\min{(L-2,M-1)}$. We have  thus set the upper bound of the sum
to $\tilde{m}$.

We now rewrite the first binomial coefficients as
\begin{equation}\label{eq:id_binom7}
\binom{L-j-2}{m-1}=\frac{(L-j-2)!}{(L-1)!}\binom{L-1}{m+1}m(m+1)(L-m-2)_{j-1},
\end{equation}
and the second one as in \eqref{eq:id_binom6},
 obtaining
\begin{multline}\label{eq:Dhij}
    [D_\rmh(\xi)]_{ij}=(-1)^{L-i-j+1}x^{i-2}\frac{(L-j-2)!}{(L-1)!}
    \frac{(M-i+1)!}{M!}
    \\\times
    \sum_{m=1}^{\tilde{m}}\mu_\rmh(m)m(m+1)(m+1)_{i-1}(L-m-2)_{j-1},
\end{multline}
where $j=1,\dots,N-1$, and the discrete measure $\mu_\rmh(m)$ has been
defined in \eqref{eq:hh_measure}.  Note that the summand in
\eqref{eq:Dhij} vanishes for $m=-1$ and $m=0$. We may thus safely
extend the sum to the whole support of the measure $\mu_\rmh(m)$, that is
$[-1,\tilde{m}]$. We now have the same measure and sum-range in all
entries, and may express $\det D_\rmh(\xi)$ in terms of a discrete
log-gas.

Proceeding along the lines of Section~\ref{sub:hv_log}, let us
introduce the matrix $\tilde{D}_\rmh(\xi)$ with entries
\begin{equation}
  [\tilde{D}_\rmh(\xi)]_{ij}=
  \begin{cases}\displaystyle
    \sum_{m=-1}^{\tilde{m}}\mu_\rmh(m)m(m+1)(m+1)_{i-1}(L-m-2)_{j-1},
    &\qquad j\not=N,
    \\\displaystyle
    \sum_{m=-1}^{\tilde{m}}\mu_\rmh(m)(m+1)_{i-1}g_\rmh(m;\xi),
    &\qquad j=N.
  \end{cases}
\end{equation}
We have
\begin{equation}
  \det D_\rmh(\xi)=(-1)^{N(L-N)}x^{N(N-3)/2}\prod_{i=1}^N
  \frac{(L-i-1)!(M-i+1)!}{(L-2)!(M-1)!}
  \det \tilde{D}_\rmh(\xi),
\end{equation}
and
\begin{multline}
  \det \tilde{D}_\rmh(\xi)=(-1)^{(N-1)(N-2)/2}\sum_{m_1,\dots,m_N=-1}^{\bar{m}}
  \prod_{i=1}^N\mu_\rmh(m_i)\prod_{1\leq i<j\leq N}(m_j-m_i)
  \\\times
  \prod_{i=1}^{N-1}\left[m_i(m_i+1)m_i^{i-1}\right]g_\rmh(m_N;\xi).
\end{multline}
Antisymmetrization of the last product in the summand yields, see
Appendix \ref{app:antisym},
\begin{multline}
  \det \tilde{D}_\rmh(\xi)=\frac{(-1)^{N(N-1)/2}}{N!}
  \sum_{m_1,\dots,m_N=-1}^{\bar{m}}
  \prod_{i=1}^N\mu_\rmh(m_i)\prod_{1\leq i<j\leq N}(m_j-m_i)^2
  \\\times
  \sum_{k=1}^N\prod_{\substack{i=1 \\ i\not=k}}^{N}
  \frac{m_i(m_i+1)}{m_i-m_k}g_\rmh(m_k;\xi).
\end{multline}
As a result, the determinant of the matrix $D_\rmh(\xi)$ may be
rewritten as
\begin{equation}
\det D_\rmh(\xi)= C_3 \tau_\rmh(\xi).
  \end{equation}
Inserting it, together with the analogue expression for $\det A$, see
\eqref{eq:Zhom_log}, into \eqref{eq:hh_ofz} yields \eqref{eq:hh_log}.
\end{proof}

The generating function $h_\rmh(z)$, contrarily to $h_\rmv(z)$, is not
expressed (nor expressible) as some one-point correlation of the
considered log-gas.  Indeed, expressions \eqref{eq:hh_tau} and
\eqref{eq:hh_G} constitute a `many-point' correlation function.
However a minor modification of the measure \eqref{eq:hh_measure},
namely its multiplication by a factor $m(m+1)$, and the corresponding
restriction of the support to the interval $[1,\tilde{m}]$, together
with a redefinition of function \eqref{eq:hh_g}, namely
$g_\rmh(\xi)\to \tilde{g}_\rmh(\xi):=g_\rmh(\xi)/(m(m+1))$, yields a
genuine log-gas one-point correlation function. Note that expression
\eqref{eq:hh_tau} and its modified version discussed here, although
evidently different for finite values of $L$, $M$, $N$, have
nevertheless the same asymptotic behaviour in the scaling limit, at
leading order.

In conclusion, in Proposition~\ref{prop:hv_log} we have expressed the
generating function for the vertical boundary correlation function,
$h_\rmv(z)$, in terms of some one-point function of a discrete-log
gas.  In Proposition~\ref{prop:hh_log} we have expressed the
generating function for the horizontal boundary correlation function,
$h_\rmh(z)$, in terms of some more involved expression, which however
turns anyway into the one-point function of a discrete-log gas, at
least in the scaling limit.

A remarkable property of such one-point correlation functions is that
their asymptotic behaviour is related in a very simple way to the
expression of the (scaling limit of the) resolvent associated to the
considered log-gas, see, e.g., \cite{Zj-98,CPZj-10,CPS-19}.  The
scaling limit of the resolvent associated to the measure $\mu(m)$,
$\mu_\rmv(m)$, and $\mu_\rmh(m)$, see \eqref{eq:measure},
\eqref{eq:hv_measure}, and \eqref{eq:hh_measure}, has been evaluated
explicitely in \cite{CMP-25}.

\section*{Acknowledgements}

The authors are indebted to P. Di Francesco, M. Mucciconi, I. Prause
and P. Ruelle for stimulating discussions. FC is grateful to the Erwin
Schr\"odinger Institute (ESI), where part of this work was done, for
hospitality and support during his visit to the thematic programm
\emph{`Statistical Mechanics and Combinatorics of Discrete Planar
Structures'}, on Fall 2026. MM is grateful to IRPM, UCLouvain, where
part of this work was done, for hospitality and support.

\appendix

\section{Dual determinant representations for  $Z_\rmv(y)$
  and $Z_\rmh(\xi)$}\label{app:dual}
In Sections~\ref{sec:Zofy} and \ref{sec:Zofxi} we have worked out two
$N\times N$ determinant representations of the partition function
$Z_\rmv(y)$ and $Z_\rmh(\xi)$, respectively. As explained above and in
\cite{BP-21}, for each of these representations, another one exists,
involving the determinant of an $(L-N)\times(L-N)$ matrix.

\begin{proposition}[Burenev--Pronko \cite{BP-21}]
The partition function of the homogeneous model on the $L\times M$
lattice, with $N$-lines scalar product boundary conditions admits the
following $(L-N)\times(L-N)$ determinant representation:
\begin{equation}\label{eq:ZhomLmN}
  Z=\tilde{C}_1
  \left[d(x)\right]^L
  \det_{1\leq i,j \leq L-N}\left(
  \frac{1}{(L-i-j+1)!}\partial_x^{L-i-j+1}\frac{a(x)}{d(x)}
  \right),
\end{equation}
where
\begin{equation}\label{eq:Ct1}
  \tilde{C}_1:=(-1)^{(L-N)(L-N-1)/2}\frac{\alpha^{M(L-2N)}}{\Delta^{(M-N)(L-N)}}
  x^{\frac{L}{2}-N}
\end{equation}
and the two functions $a(x)$ and $d(x)$ are given in \eqref{eq:adofx}.  
  \end{proposition}
Representation \eqref{eq:ZhomLmN} differs from the one in
\cite{BP-21}, see Eq.~(3.10) therein, only by a rearrangement of rows and
columns in reverse order, $i\to N-i+1$ and $j\to N-j+1$.

\begin{proposition}
  The partition function of the model with one vertical inhomogeneity,
  $Z_\rmv(y)$, admits the following $(L-N)\times(L-N)$ determinant
  representation:
\begin{multline}\label{eq:ZofyLmN}
  Z_\rmv(y)=\tilde{C}_1 [d(x)]^{L-1}d(y)
  \\
  \times\det_{1\leq i,j\leq L-N}\left(
  \sum_{k=0}^{\infty}\frac{(y-x)^k}{(L+k-i)!}
  \partial_x^{L+k-i}\frac{a(x)}{d(x)}
  \bigg\vert
  \frac{1}{(L-i-j+1)!}\partial_x^{L-i-j+1}\frac{a(x)}{d(x)}\right),
\end{multline}
where the vertical line separates the first column, $j=1$ from the
remaining $L-N-1$ ones, labelled $j=2,\dots,L-N$. The constant
$\tilde{C}_1$ has been defined in \eqref{eq:Ct1} and the two functions
$a(x)$ and $d(x)$ are given in \eqref{eq:adofx}.
\end{proposition}

It is easily checked that, as $y\to x$, representation
\eqref{eq:ZofyLmN} for $Z_\rmv(y)$ reduces to representation
\eqref{eq:ZhomLmN} for $Z$, as it should.

Concerning the partition function with one horizontal inhomogeneity,
$Z_\rmh(\xi)$, this is readily obtained by replacing in
\eqref{eq:ZhomLmN} the function $a(x)$ and $d(x)$ with $a(x;\xi)$ and
$d(x;\xi)$.

Given the $(L-N)\times(L-N)$ determinant representations, the
derivation of the corresponding $(L-N)$-fold contour integral
representations, or of the $(L-N)$-particle discrete log-gases, may be
done along the lines provided in the main text for the $N\times N$
representations.

\section{Partial homogeneous limit: $N$  vertical
  inhomogeneities}\label{app:Nihom}

We consider the partition function of the inhomogeneous model
$Z(\vec{x};\vec{\xi})$ in a situation where the homogeneous limit is
performed on all horizontal spectral parameters, but only on a subset
of the vertical ones. For simplicity, we consider first the case $L\geq
2N$.  Specifically, we define
\begin{equation}
  Z(\mathbf{y}):=\lim_{x_1,\dots,x_{L-N}\to x}\lim_{\xi_1,\dots,\xi_M\to 1}
  Z(x_1,\dots,x_{L-N},y_1,\dots,y_N;\xi_1,\dots,\xi_M),
\end{equation}
where we have renamed $x_{L-N+j}\to y_j$, $j=1,\dots,N$, and 
introduced the notation
$\mathbf{y}:=\{y_1,\dots,y_N\}$.  As mentioned in
Section~\ref{sec:model}, the partition function $Z(\vec{x};\vec{\xi})$
of the fully inhomogeneous model is invariant under permutations of
the subset of vertical spectral parameters
$\{x_{L-N+j}\}_{j=1,\dots,N}$, thus 
$Z(\mathbf{y})$ is invariant under permutations of the $y_j$'s,
$j=1,\dots,N$.  The following holds.

\begin{proposition}
The partially homogeneous partition function $Z(\mathbf{y})$, in the case
$L\geq 2N$, admits the following representation:
\begin{multline}\label{eq:Zofys_final}
  Z(\mathbf{y})= (-1)^{N(N-1)/2}C_1 
  \frac{1}{\prod_{1\leq i<j\leq N}
      (y_j-y_i)} a(x)^{L-N}\prod_{i=1}^N a(y_i)
    \\
    \times
    \det_{1\leq i,j\leq N}\left(
    \sum_{k=0}^\infty\frac{(y_j-x)^k}{(k+L-N-i+1)!}\partial_x^{k+L-N-i+1}
    \frac{d(x)}{a(x)}
    \right),
\end{multline}
where the constant $C_1$ and the functions $a(x)$ and $d(x)$ have been
defined in \eqref{eq:C1} and \eqref{eq:adofx}, respectively.
\end{proposition}

\begin{proof} 
By following the usual procedure, that is Taylor expansion and column
subtraction, along the lines of \cite{ICK-92}, we get, in analogy
with \cite{BP-21}, the following expression for the partially
homogeneous partition function $Z(\mathbf{y})=Z(y_1,\dots,y_N)$:
\begin{equation}\label{eq:Zofys_start}
 Z(\mathbf{y})= \frac{\alpha^{M(L-2N)}}{\Delta^{(M-N)(L-N)}}
 \frac{x^{\frac{L}{2}-N}}{\prod_{1\leq i<j\leq N}(y_j-y_i)
   \prod_{j=1}^N(y_j-x)^{L-N}} \det\mathcal{Q}_{L,N}(\mathbf{y})
\end{equation}
where the $L\times L$ matrix $\mathcal{Q}_{L,N}(\mathbf{y})$ reads
\begin{equation}
  (\mathcal{Q}_{L,N}(\mathbf{y}))_{ij}=\left(\begin{array}{l|l}
  \frac{1}{(j-1)!}\partial_x^{j-1}\left[d(x)x^{i-1}\right] &
  d(y_{N-L+j})y_{N-L+j}^{i-1} \\ &
  \\ \frac{1}{(j-1)!}\partial_x^{j-1}\left[a(x)x^{i-N-1}\right] &
  a(y_{N-L+j})y_{N-L+j}^{i-N-1}
    \end{array}\right),
\end{equation}
where the vertical bar separates the first $L-N$, columns,
$j=1,\dots,L-N$, from the last ones, $j=L-N+1,\dots,L$, and the two
lines of the matrix refer to the first $N$ rows, $i=1,\dots, N$, and
to the last $L-N$ rows, $i=N+1,\dots,L $, respectively. Also, the two
functions $a(x)$ and $d(x)$ have been defined in  \eqref{eq:adofx}.

We now go through the procedure explained in \cite{BP-21}, Sect.~3.1,
to obtain a determinant representation of size $N$ (or $L-N$).  First,
by repeated subtraction of rows, it can be shown that
\begin{equation}\label{eq:Zofys_1}
  \det \mathcal{Q}_{L,N}(\mathbf{y})=\det\tilde{\mathcal{Q}}_{L,N}(\mathbf{y}),
\end{equation}
where
\begin{equation}\label{eq:qtilde_nvh}
  (\tilde{\mathcal{Q}}_{L,N}(\mathbf{y}))_{ij}=\left(\begin{array}{l|l}
  \frac{1}{(j-i)!}\partial_x^{j-i}d(x)&
  (y_{N-L+j}-x)^{i-1}d(y_{N-L+j}) \\ &
  \\ \frac{1}{(j+N-i)!}\partial_x^{j+N-i}a(x) &
  (y_{N-L+j}-x)^{i-N-1}a(y_{N-L+j})
    \end{array}\right).
\end{equation}
Here and below, we set
\begin{equation}
  \frac{1}{n!}\partial_x^nf(x)=0,\qquad n =-1,-2,\dots.
  \end{equation}
The matrix \eqref{eq:qtilde_nvh} can be viewed as having a block form
\begin{equation}
  \tilde{\mathcal{Q}}_{L,N}(\mathbf{y})=\begin{pmatrix}
    \mathcal{A} & \mathcal{B} \\  \mathcal{C} & \mathcal{D}
    \end{pmatrix},
\end{equation}
where only matrices $\mathcal{B}$ and $\mathcal{D}$ depend on the
$y$'s. We note that one can always choose either $\mathcal{A}$ or
$\mathcal{C}$ to be an upper triangular square matrix (of size
$N\times N$ or $(L-N)\times(L-N)$, respectively). Let us focus here on
the second case.  This means choosing
\begin{align}
  (\mathcal{A})_{ij}&=\frac{1}{(j-i)!}\partial_x^{j-i}d(x),
  &&\begin{cases}i=1,\dots,N\\j=1,\dots,L-N\end{cases}\\
     (\mathcal{B})_{ij}&=(y_{j}-x)^{i-1}d(y_{j}),
  &&\begin{cases}i=1,\dots,N\\j=1,\dots,N\end{cases}\\
      (\mathcal{C})_{ij}&=\frac{1}{(j-i)!}\partial_x^{j-i}a(x),
  &&\begin{cases}i=1,\dots,L-N\\j=1,\dots,L-N\end{cases}\\
     (\mathcal{D})_{ij}&=(y_j-x)^{i-1}a(y_j),
  &&\begin{cases}i=1,\dots,L-N\\j=1,\dots,N\end{cases}.
\end{align}
We may now  write
\begin{equation}\label{eq:Qt_ABCD}
  \det\tilde{\mathcal{Q}}_{L,N}(\mathbf{y})=(-1)^{N(L-N)}\det\mathcal{C}
  \cdot\det(\mathcal{B}-\mathcal{A}\mathcal{C}^{-1}\mathcal{D}).
\end{equation}
Clearly, $\det\mathcal{C}=[a(x)]^{L-N}$. Also, the matrix
$\mathcal{C}$, being upper triangular, and furthermore, of Toeplitz
form, may be easily inverted:
\begin{equation}
  (\mathcal{C}^{-1})_{jk}=\frac{1}{(k-j)!}\partial_x^{k-j}\frac{1}{a(x)},
  \qquad j,k=1,\dots,L-N.
\end{equation}
We thus have
\begin{align}
  (\mathcal{A}\mathcal{C}^{-1})_{ik}
  &=\sum_{j=1}^{L-N}\frac{1}{(j-i)!}\partial_x^{j-i}d(x)
  \frac{1}{(k-j)!}\partial_x^{k-j}\frac{1}{a(x)}
  \\
  &=\frac{1}{(k-i)!}\partial_x^{k-i}\frac{d(x)}{a(x)},
  \end{align}
where $i=1,\dots,N$ and $k=1,\dots,L-N$.
Similarly,
\begin{align}
  (\mathcal{A}\mathcal{C}^{-1}\mathcal{D})_{il}
  &=\sum_{k=1}^{L-N}\frac{1}{(k-i)!}\partial_x^{k-i}\frac{d(x)}{a(x)}
  (y_l-x)^{k-1}a(y_l)
  \\
  &=\sum_{k=0}^{L-N-i}\frac{(y_l-x)^k}{k!}\partial_x^{k}\frac{d(x)}{a(x)}
  (y_l-x)^{i-1}a(y_l),
  \label{eq:ACDilbis}
  \end{align}
where $i=1,\dots,N$ and $l=1,\dots,N$.

It follows that
\begin{align}
  (\mathcal{B}-\mathcal{A}\mathcal{C}^{-1}\mathcal{D})_{il}&=
  (y_l-x)^{i-1}d(y_l)-\sum_{k=0}^{L-N-i}\frac{(y_l-x)^k}{k!}
  \partial_x^{k}\frac{d(x)}{a(x)}(y_l-x)^{i-1}a(y_l),
  \\
  &=(y_l-x)^{i-1}a(y_l)\left[\frac{d(y_l)}{a(y_l)}-\sum_{k=0}^{L-N-i}
    \frac{(y_l-x)^k}{k!}
  \partial_x^{k}\frac{d(x)}{a(x)}      \right],
\end{align}
for $i,l=1,\dots,N$. As long as $x\not=1$, and $|y-x|<|x-1|$, the
function $\frac{d(y)}{a(y)}$ may be expanded in Taylor series around
$x$, yielding
\begin{align}
  (\mathcal{B}-\mathcal{A}\mathcal{C}^{-1}\mathcal{D})_{il}&=a(y_l)
  \sum_{k=L-N-i+1}^\infty\frac{(y_l-x)^{k+i-1}}{k!}\partial_x^k\frac{d(x)}{a(x)}
  \\
  &= a(y_l) \sum_{k=0}^\infty\frac{(y_l-x)^{L-N+k}}{(k+L-N-i+1)!}
  \partial_x^{k+L-N-i+1}\frac{d(x)}{a(x)},
\end{align}
for $i,l=1,\dots,N$.  Finally, recalling \eqref{eq:Zofys_start},
\eqref{eq:Zofys_1}, and \eqref{eq:Qt_ABCD}, we recover
\eqref{eq:Zofys_final}.
\end{proof}

It may be easily checked that, performing the homogeneous limit on the
remaining spectral parameters, $y_1,\dots,y_N\to x$, in this order, and
using column subtraction, the determinant in \eqref{eq:Zofys_final}
  may be replaced, at leading order, by
\begin{equation}
  \prod_{j=1}^N (y_j-x)^{j-1}\det_{1\leq i,j\leq N}\left(
  \frac{1}{(j+L-N-i)!}\partial_x^{j+L-N-i} \frac{d(x)}{a(x)} \right),
\end{equation}
while the Vandermonde determinant in the denominator of
\eqref{eq:Zofys_final} may be replaced, again at leading order, by
$\prod_{j=1}^N(y_j-x)^{j-1}$, thus reproducing \eqref{eq:ZhomN}.
Similarly, performing the homogeneous limit on all spectral
parameters, but one, $y_1,\dots,y_{N-1}\to x$, $y_N=y$, we easily
recover \eqref{eq:ZofyN}.

Extension to the case $L<2N$ is straightforward. The derivation is
essentially the same. The representation \eqref{eq:Zofys_start}
has a corrective factor 
\begin{equation}
  \prod_{j=1}^{2N-L}\sqrt{\frac{x}{y_j}},
\end{equation}
which propagates along the proof till \eqref{eq:Zofys_final}.

Also, one could consider a partial homogeneous limit with $L-N$
inhomogeneities, specifically, with $x_i\to x$, $i=1,\dots,N$, and $x_i\to
y_{i-N}$, $i=N+1,\dots,L$. Then, along the lines of \cite{BP-21}, one
may derive by similar calculations an alternative, `dual',
representation, this time of size $L-N$. We report it here for
completeness:
\begin{multline}
  Z(y_1,\dots,y_{L-N})=(-1)^{(L-N)(L-N-1)/2}\tilde{C}_1
  \frac{1}{\prod_{1\leq i<j\leq L-N} (y_j-y_i)}
  \\  \times 
  d(x)^{N}\prod_{i=1}^{L-N} d(y_i)
\det_{1\leq i,j\leq
    L-N}\left(
  \sum_{k=0}^\infty\frac{(y_j-x)^k}{(k+N-i+1)!}\partial_x^{k+N-i+1}
  \frac{a(x)}{d(x)} \right).
\end{multline}
By performing the homogeneous limit on part or all spectral
parameters, one reproduces the expected results, \eqref{eq:ZofyLmN}
above, and Eq.~(3.10) of \cite{BP-21}, respectively.

\section{Antisymmetrization}\label{app:antisym}

We recall here a few standard identities that are widely used in the
main text.  Let $f(z_1,\dots,z_n)$ a meromorphic function on
$\mathbb{C}^n$. We introduce the antisymmetrizer
\begin{equation}
\Asym_{z_1,\ldots,z_n}[f(z_1,\dots,z_s)]= \sum_{\sigma}(-1)^{[\sigma]}
f(z_{\sigma_1},\dots,z_{\sigma_n}),
\end{equation}
where the sum is taken over permutations $\sigma:(1,\dots, n)\mapsto
(\sigma_1,\dots,\sigma_n)$, and $[\sigma]$ denotes the parity of
$\sigma$.  A trivial, yet fundamental identity reads
\begin{equation}
  \Asym_{z_1,\ldots,z_n}\left[\prod_{i=1}^n (z_i-a)^{i-1}\right]=
  \prod_{1\leq i<j\leq n} (z_j-z_i),
\end{equation}
for any $a\in\mathbb{C}$.  Furthermore, it follows from the well known
Andr\'eief identity that, for arbitrary values of the complex
parameters $a$, $b$, $c$, and $d$,
\begin{equation}
  \det_{1\leq i,j\leq n}
  \left[ \int_\gamma (z-a)^{i-1}(z-b)^{j-1} f(z)\rmd z\right] =
  \det_{1\leq i,j\leq n}
  \left[ \int_\gamma (z-c)^{i-1}(z-d)^{j-1} f(z)\rmd z\right]. 
\end{equation}
Here the function $f(z)$ and the integration contour $\gamma$ are also
arbitrary, provided that all integrals exist.

Another useful identity, stated here in various forms, used in the
derivation of the log-gas representations in the main text, is
\begin{align}
  \Asym_{z_1,\ldots,z_n}\left[\prod_{j=1}^{n-1} z_j^{j-1}f(z_n)\right]
  &=\sum_{k=1}^n(-1)^{n-k}f(z_k)
  \prod_{\substack{ 1\leq i<j\leq n \\ i,j\not=k}}
  (z_j-z_i)
  \\
  &=\prod_{1\leq i<j\leq n}(z_j-z_i)\sum_{k=1}^n
  \frac{f(z_k)}{\prod_{\substack{j=1 \\ j\not=k}}^n(z_k-z_j)}
  \\
  &=  \prod_{1\leq i<j\leq n}(z_j-z_i)
  \oint_{\mathcal{C}_{z_1,\dots,z_n}}\frac{f(t)}{\prod_{j=1}^n(t-z_j)}
  \frac{\rmd t}{2\pi\rmi}.
\end{align}
In the last line the integration contour encloses all $z_j$'s, and no
other singularity of the integrand.

\section{A  useful identity}\label{app:useful_id}

Let
\begin{equation}
  I=I(\alpha;a,b,c):=\oint_{\mathcal{C}_0}\frac{(z-1)^a(z-\alpha)^b}{z^c}
  \frac{\rmd z}{2\pi\rmi},
  \qquad a, b, c\in\mathbb{N}.
\end{equation}
The following holds:
\begin{equation}\label{eq:useful_id1}
 I(\alpha;a,b,c)=\frac{(-1)^{a+b-c+1}}{\alpha^{c-b-1}}
  \sum_{m\geq 0}\binom{a}{m}\binom{b}{c-m-1}\alpha^m.
\end{equation}
Note that the integral $I$ vanishes unless $a+b\geq c-1$.
\begin{proof}
Evaluating $I$ as the residue of its integrand at $z=0$, we readily get
\begin{align}
  I&=\frac{1}{(c-1)!}\partial_z^{c-1}
  \left[(z-1)^a(z-\alpha)^b\right]_{z=0}
  \\
  &=\frac{1}{(c-1)!}\sum_{m=0}^{c-1}\binom{c-1}{m}
  \partial_z^m (z-1)^a\,
  \partial_z^{c-m-1}(z-\alpha)^b\bigg\vert_{z=0}
  \\
  &=\frac{1}{(c-1)!}\sum_{m=0}^{c-1}\binom{c-1}{m}
  \frac{a!}{(a-m)!}(-1)^{a-m} 
  \frac{b!}{(b-c+m+1)!}(-\alpha)^{b-c+m+1}
  \\
  &=\frac{(-1)^{a+b-c+1}}{\alpha^{c-b-1}}
  \sum_{m\geq 0}^{c-1}\binom{a}{m}\binom{b}{c-m-1}\alpha^m.
\end{align}
Noting that the first binomial coefficient vanishes for $m>a$, and the
second one for $m>c-1$, we may replace the upper bound of the sum
with $\min{(a,c-1)}$, or simply drop it, hence recovering the RHS of
\eqref{eq:useful_id1}.
\end{proof}

\bibliography{5vm-bcf_bib}
\end{document}